\documentclass[12pt,journal,onecolumn]{IEEEtran}
\usepackage{amsmath,amssymb,amsthm}
\usepackage{graphicx,booktabs,array,tabularx,longtable}
\usepackage{cite,float,url}
  \usepackage[T1]{fontenc}
  \usepackage[utf8]{inputenc}
  \usepackage{times}
\usepackage{microtype}
  \newtheorem{theorem}{Theorem}
  \newtheorem{lemma}{Lemma}
  \newtheorem{proposition}{Proposition}
  
  \theoremstyle{definition}
  \newtheorem{definition}{Definition}
  \newtheorem{example}{Example}
  
\theoremstyle{plain}
\newfloat{algorithm}{tbp}{loa}
\floatname{algorithm}{Algorithm}
\usepackage[hidelinks,unicode]{hyperref}
\newcommand{\cS}{\mathcal{S}}
\newcommand{\supp}{\mathcal{I}}
\newcommand{\htn}{\operatorname{ht}}
\newcommand{\Local}{\operatorname{Local}}
\newcommand{\Core}{\operatorname{Core}}

\newcommand{\ceil}[1]{\left\lceil #1\right\rceil}
\newcommand{\floor}[1]{\left\lfloor #1\right\rfloor}

\newcolumntype{Y}{>{\raggedright\arraybackslash}X}

\allowdisplaybreaks[2]
\newcommand{\ScaleEnglishFigureGraphics}{%
    \let\UnscaledFigureGraphics\includegraphics
    \renewcommand{\includegraphics}[2][]{%
      \scalebox{0.94}{\UnscaledFigureGraphics[##1]{##2}}}%
}

\newenvironment{widefigure}[1][t]
  {\begin{figure}[#1]\ScaleEnglishFigureGraphics}{\end{figure}}

\newenvironment{layoutgather}{}{}
\newcommand{\ColumnBreak}{}
\newcommand{\ColumnQuad}{\quad}

\newcommand{\ColumnTightSpacing}{}

\hypersetup{pdftitle={Complexity-Latency Tradeoffs for Two-Input Extrinsic Computation Structures},pdfauthor={Teng Lu, Xuan He, Xiaohu Tang, and Xiao Ma}}
\title{Complexity--Latency Tradeoffs for Two-Input Extrinsic Computation Structures}
\author{Teng~Lu, Xuan~He, Xiaohu~Tang, and Xiao~Ma%
\thanks{Teng~Lu and Xiao~Ma are with the School of Computer Science and Engineering, Guangdong Key Laboratory of Information Security Technology, Sun Yat-sen University, Guangzhou 510006, China (e-mail: \mbox{\href{mailto:luteng@mail.sysu.edu.cn}{luteng@mail.sysu.edu.cn}}; \mbox{\href{mailto:maxiao@mail.sysu.edu.cn}{maxiao@mail.sysu.edu.cn}}).}%
\thanks{Xuan~He and Xiaohu~Tang are with the Information Coding and Transmission Key Lab of Sichuan Province, Southwest Jiaotong University, Chengdu 611756, China (e-mail: \mbox{\href{mailto:xhe@swjtu.edu.cn}{xhe@swjtu.edu.cn}}; \mbox{\href{mailto:xhutang@swjtu.edu.cn}{xhutang@swjtu.edu.cn}}).}}
\begin{document}
\bstctlcite{TITrefstyle}
\maketitle
\begin{abstract}
Extrinsic node computations generate $n$ outputs, each aggregating all but one of $n$ inputs through shared two-input operations. For $n\ge3$, the minimum latency is $h(n)=\ceil{\log_2(n-1)}$ and the unconstrained minimum complexity is $3n-6$. We construct grouped graphs with complexity $4n+O(\sqrt n\log n)$ within $h(n)+1$ layers, reducing the $\Theta(n\log n)$ minimum-latency complexity along $n=2^d+1$ to linear order with one extra layer. Iterated input pairing and reverse output recovery yield $(3+2^{1-k})n+o(n)$ nodes within $h(n)+k$ layers for every fixed integer $k\ge1$, halving the asymptotic coefficient gap to $3$ with each additional layer. At strict minimum latency, output-branch fusion and two-cycle shared cores give complexity at most $(5+2^{1-s})n+O_s(\sqrt n\log n)$ for every fixed integer $s\ge1$ throughout $3\cdot2^s+1\le n\le(\frac34+2^{-s-2})2^{h(n)}$, establishing $C^*(n,h(n))=\Theta(n)$ in these regimes. The same approach yields four-layer graphs with $42$ and $46$ nodes at $n=13$ and $14$, respectively, strictly improving the existing dynamic-programming construction at minimum latency and showing that its optimality conjecture does not hold in general.
\end{abstract}
\section{Introduction}\label{sec:introduction}
Message-passing algorithms on factor graphs and iterative low-density parity-check (LDPC) decoders repeatedly update a node's outgoing messages from its incoming messages \cite{kschischang2001,gallager1962,richardson2001}. A degree-$n$ node produces $n$ extrinsic outputs, each aggregating the $n-1$ inputs other than the one on its own edge. Once the elementary two-input operation is chosen, the organization of these overlapping computations determines both the number of computation units and the longest dependency path, the two structural metrics studied in~\cite{he2022}. Practical sum-product and min-sum processors use two-input arithmetic and comparison operations, together with shared intermediate results \cite{hu2001,chen2005,lee2015,sham2013,lu2016,hailes2018}. Finite-alphabet, mutual-information-maximizing, and information-bottleneck decoders likewise organize discrete mappings into two-input lookup-table (LUT) trees and related shared architectures \cite{kurkoski2008,planjery2013,romero2016,lewandowsky2018,meidlinger2020,meidlinger2015,tseng2022,ghanaatian2018,lewandowsky2019,kang2022,wang2022,monsees2022,mohr2025}. In high-rate optical LDPC decoding, larger node degrees increase LUT-memory demands and make shared computations especially relevant \cite{stark2018}; recursive LUT designs \cite{zhu2023} and binary-union all-but-one constructions \cite{kmet2026} provide further settings with overlapping input dependencies.

Two elementary implementations illustrate the cost of organizing this sharing. Computing the outputs with independent balanced binary trees achieves depth $\ceil{\log_2(n-1)}$, but each tree has $n-2$ computation nodes, so the $n$ outputs require $n(n-2)$ two-input units. Instantiating these trees in parallel replicates arithmetic circuitry or LUT storage as the node degree grows. A forward--backward chain instead reuses prefix and suffix aggregates and needs only $3n-6$ operations, but its longest dependency path has $n-2$ stages. This serial dependence increases the combinational critical path or the number of pipeline stages. The central design problem is therefore how to share intermediate computations across the overlapping outputs while controlling both hardware or computational cost and processing latency.

The directed binary shared-computation graph model in~\cite{he2022} formalizes this tradeoff. It establishes the unconstrained minimum complexity $3n-6$, attainable with roughly $2\log_2 n$ layers, and the minimum latency $h(n)=\ceil{\log_2(n-1)}$, at which the exact minimum complexity is $n\log_2(n-1)$ along $n=2^d+1$. For intermediate budgets, a hierarchical grouping construction evaluated by dynamic programming gives the uniform upper bound $n\ceil{\log_2 n}-2$, and its optimality over all feasible budgets was conjectured. This picture leaves two questions. First, how does complexity change just above minimum latency: can one additional layer, or a fixed number of additional layers, already reduce superlinear complexity to $O(n)$, and how quickly can the linear coefficient approach the universal floor $3$? Second, the recursive grouping branch waits for an intergroup core output to finish before combining it with a local result in an extra layer. Can local combinations instead overlap with deeper core branches to reduce node counts and attain linear complexity even at strict minimum latency?

We answer these questions constructively through grouping, iterated pairing and recovery, and output-branch fusion. The three contributions correspond to Sections~\ref{sec:grouped}--\ref{sec:enhancement}.
\begin{enumerate}
\item \emph{One additional layer.} Grouping inputs into blocks of order $\sqrt n$ balances local sharing against a fast intergroup core. For every $n\ge3$, the deterministic grouped construction has an explicit finite-size bound and satisfies
\[
C^*(n,h(n)+1)\le4n+O(\sqrt n\log n).
\]
Along $n=2^d+1$, one extra layer therefore reduces the $\Theta(n\log n)$ minimum-latency complexity to linear order.
\item \emph{A fixed latency allowance.} Iteratively pairing inputs and recovering outputs in reverse order gives, for every fixed integer $k\ge1$,
\[
C^*(n,h(n)+k)\le(3+2^{1-k})n+o(n).
\]
The construction includes an explicit finite-size guarantee, and each additional allowed layer halves the asymptotic coefficient gap to $3$.
\item \emph{Strict minimum latency.} Output-branch fusion combines a local result with a shallower core branch while a deeper branch is still being computed. With two-cycle shared cores, for every fixed integer $s\ge1$ throughout the intervals $3\cdot2^s+1\le n\le(\frac34+2^{-s-2})2^{h(n)}$, it yields
\[
C^*(n,h(n))\le(5+2^{1-s})n+O_s(\sqrt n\log n).
\] For $s=1$, the upper endpoint is $(7/8)2^{h(n)}$. The same design principle gives four-layer graphs with $42$ and $46$ nodes at $n=13$ and $14$, respectively, strictly improving the dynamic-programming construction of~\cite{he2022} at minimum latency: $42<45$ and $46<50$. These explicit structures show that its optimality conjecture does not hold in general.
\end{enumerate}

The rest of this paper is organized as follows. Section~\ref{sec:model} presents the computation model, known endpoint and tradeoff results, and the three main complexity--latency bounds. Sections~\ref{sec:grouped}, \ref{sec:slack}, and~\ref{sec:enhancement} develop the grouped construction, pairing and recovery, and output-branch fusion, respectively. Section~\ref{sec:conclusion} concludes the paper, and \hyperref[app:algorithm]{the Appendix} specifies the reference recurrence and graph verification.

\section{Computation Model and Main Bounds}\label{sec:model}
\subsection{Computation Model and Shared Structures}\label{subsec:structure_model}
An illustrative extrinsic computation over an associative and commutative binary operation $\oplus$ is
\[
y_j=\bigoplus_{i\in[n]\setminus\{j\}}x_i,\qquad j\in[n].
\]
We adopt the directed binary computation-structure model of~\cite{he2022}. Let $X=\{x_1,\ldots,x_n\}$ be the input set and $Y=\{y_1,\ldots,y_n\}$ the designated output set. Following~\cite{he2022}, for a vertex $v$ in a directed acyclic graph $S$, let $E(v,S)$ be the subgraph induced by $v$ and all its ancestors, called its entering tree when this subgraph is a tree. Edges point from operands to the computation using them. A directed binary tree has two incoming edges at every nonleaf vertex. Comparisons of entering trees retain the input and designated-output labels; all other vertices are unlabeled. We use $[n]=\{1,\ldots,n\}$, and all logarithms have base two.

\begin{definition}[Shared structure \cite{he2022}]\label{def:general_structure}
A structure $S$ is a directed acyclic graph such that (i) its vertices with no incoming edges are exactly $X$; (ii) $E(v,S)$ is a directed binary tree for every vertex $v$; and (iii) distinct vertices have distinct entering trees under label-preserving isomorphism.
\end{definition}
\begin{definition}[All-but-one computation \cite{he2022}]\label{def:structure}
For $n\ge3$, let $\cS_n$ be the class of structures whose sinks are exactly $Y$ and for which $E(y_j,S)$ has leaf set $X\setminus\{x_j\}$ for every $j\in[n]$.
\end{definition}
\begin{definition}[Complexity and latency \cite{he2022}]\label{def:metrics}
The complexity $c(S)$ is the number of noninput vertices, including output vertices. The latency $l(S)$ is the length, in edges, of a longest directed path in $S$.
\end{definition}
The full structure is a DAG because computations follow their dependencies, and it can share a vertex among several output trees. Within one entering tree, however, the two incoming branches cannot share an ancestor: the inputs supporting that ancestor would then be used twice in the same computation. Binary entering trees therefore require disjoint predecessor supports. Write $\supp(v)$ for the set of inputs supporting $v$, and denote a binary gate with predecessors $u,w$ by $v=(u,w)$. The local support condition is
\begin{equation}\label{eq:disjoint}
\supp(u)\cap\supp(w)=\varnothing,\qquad
\supp(v)=\supp(u)\cup\supp(w).
\end{equation}
Thus every required input appears once in each output tree, while a shared computation vertex is counted once across outputs. The distinct-tree condition removes duplicate structural copies of the same input-labeled computation tree. With inputs ready at time zero and one layer per gate, the heights satisfy
\begin{align}
\htn(x_j)&=0,\qquad \htn(v)=1+\max\{\htn(u),\htn(w)\},\label{eq:height}\\
l(S)&=\max_j\htn(y_j).\label{eq:height_model}
\end{align}
Since disjoint predecessor supports~\eqref{eq:disjoint} prevent incoming branches from sharing an ancestor, constructing gates topologically under this condition with $\supp(y_j)=X\setminus\{x_j\}$, merging identical input-labeled subtrees across outputs, and pruning unused nodes directly yields a structure in $\cS_n$ without increasing complexity or latency.

\begin{example}[Five-input shared structure and entering tree]\label{ex:model5}
Consider the five-input structure formed by the internal computations and central output
\[
\begin{gathered}
a=(x_1,x_2),\qquad b=(x_4,x_5),\\
u=(a,x_3),\quad y_3=(a,b),\quad v=(x_3,b),
\end{gathered}
\]
and the remaining outputs
\[
\begin{aligned}
y_1&=(x_2,v),& y_2&=(x_1,v),\\
y_4&=(u,x_5),& y_5&=(u,x_4).
\end{aligned}
\]
The supports of the two operands at every gate are disjoint. For instance, $\supp(v)=\{x_3,x_4,x_5\}$ is disjoint from $\supp(x_2)=\{x_2\}$, so $y_1$ has precisely the required support $X\setminus\{x_1\}$. The four internal nodes $a,b,u,v$ are shared across the five output trees, giving complexity $c(S)=4+5=9$. The inputs have height zero; $a,b$ have height one; $u,y_3,v$ have height two; and $y_1,y_2,y_4,y_5$ have height three. Thus $l(S)=3$.

Figure~\ref{fig:model5}(a) draws the DAG from the inputs at the bottom to the outputs above them. The entering tree $E(y_1,S)$ in Fig.~\ref{fig:model5}(b) contains the leaves $\{x_2,x_3,x_4,x_5\}$, each exactly once. It contains $v$ and $b$, which also feed other outputs in the complete DAG. This example distinguishes reuse across outputs from the disjointness required within each entering tree.
\end{example}
\begin{widefigure}[t]
\centering
\includegraphics[width=\linewidth]{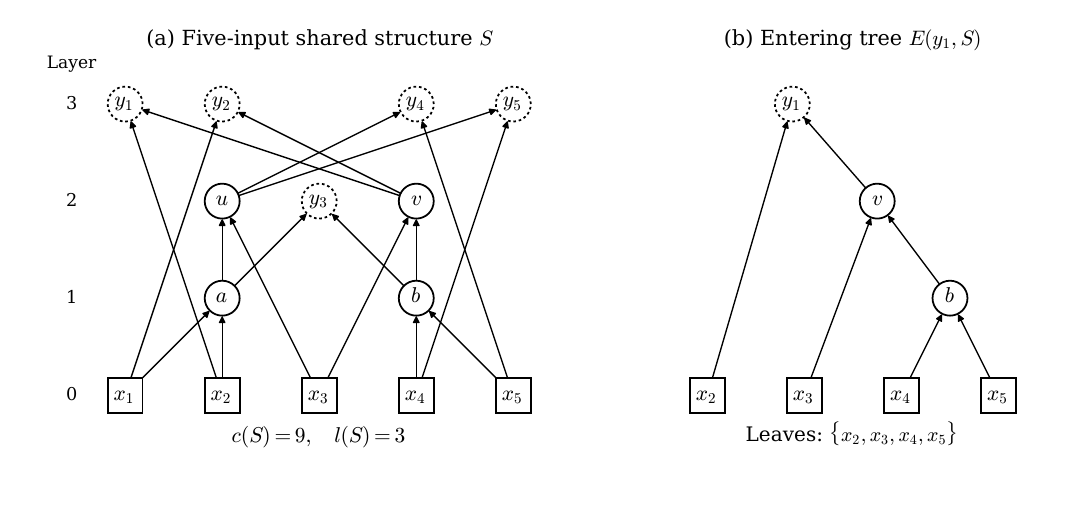}
\caption{A five-input shared structure and its entering tree, drawn from operands below to computations above. (a) The full DAG has $c(S)=9$ and $l(S)=3$; $y_3$ is ready at layer two and the other outputs at layer three. (b) The entering tree $E(y_1,S)$ has leaf set $X\setminus\{x_1\}$. Squares denote inputs, circles denote computation nodes, and dashed circles denote outputs.}\label{fig:model5}
\end{widefigure}

\subsection{Known Endpoint and Tradeoff Bounds}\label{subsec:known_bounds}
For every $n\ge3$, the universal bounds established in~\cite{he2022} are
\begin{equation}\label{eq:known}
c(S)\ge3n-6,\qquad l(S)\ge h(n):=\ceil{\log(n-1)}.
\end{equation}
Both bounds are individually attainable. We write the corresponding latency-constrained complexity problem as
\begin{equation}\label{eq:constrained_optimum}
\begin{layoutgather}
C^*(n,\tau)=\min\{c(S):S\in\cS_n,\ l(S)\le\tau\},\ColumnQuad
\tau\in\mathbb Z_{\ge0},
\end{layoutgather}
\end{equation}
where the minimum of an empty set is $+\infty$. For $n=2$, the direct connections $y_1=x_2$ and $y_2=x_1$ have zero computation nodes and zero latency, giving $C^*(2,\tau)=0$ for every $\tau\ge0$, as in~\cite{he2022}. We denote them by $B_{2,1}$ and $S_{2,k}$. All subsequent constructions merge identical input-labeled subtrees and prune unused nodes by default.

A CO structure has $c(S)=3n-6$. The exact minimum latency among CO structures established in~\cite{he2022} is
\begin{equation}\label{eq:co_min_latency}
l_{\mathrm{CO}}(n)=\delta+\ceil{\log(n-2^\delta)},
\qquad \delta=\floor{\log(n/2)}.
\end{equation}
An LO structure has $l(S)=h(n)$. Along $n=2^d+1$ with integer $d\ge1$, cyclic doubling in~\cite{he2022} attains the exact boundary value
\[
C^*(n,d)=nd=n\log(n-1).
\]
The endpoint results imply that $C^*(n,\tau)=+\infty$ for $\tau<h(n)$ and $C^*(n,\tau)=3n-6$ for every $\tau\ge l_{\mathrm{CO}}(n)$. Thus the nontrivial tradeoff interval consists precisely of the integer budgets
\[
h(n)\le\tau\le l_{\mathrm{CO}}(n)-1.
\]
Within this interval no CO structure is feasible; because node counts are integers, $C^*(n,\tau)\ge3n-5$.

Construction~4 of~\cite{he2022}, evaluated by its Algorithm~1, provides structures for every feasible budget. Its recursive grouping branch partitions the inputs into groups, computes each group's local complements and total, feeds the group totals into an intergroup core, and combines a completed core output with the corresponding local complement in a final layer. Optimizing the group sizes, the core, and the local structures gives the returned complexity $\phi_H(n,\tau)$; \hyperref[app:algorithm]{the Appendix} specifies the full recurrence. The uniform guarantee in~\cite{he2022} is
\begin{equation}\label{eq:reference_tradeoff}
\begin{layoutgather}
C^*(n,\tau)\le\phi_H(n,\tau)\le n\ceil{\log n}-2,\ColumnQuad
\tau\ge h(n).
\end{layoutgather}
\end{equation}
Conjecture~1 of~\cite{he2022} states that $\phi_H(n,\tau)=C^*(n,\tau)$ for all feasible budgets. Section~\ref{sec:enhancement} gives constructions with smaller node counts at the same budgets.

\begin{example}[Minimum-latency structure at five inputs]\label{ex:tradeoff5}
For five inputs, $h(5)=2<l_{\mathrm{CO}}(5)=3$. Example~\ref{ex:model5} attains the minimum complexity $3(5)-6=9$, but its three layers exceed the strict minimum-latency budget. At latency two, a three-input aggregate already requires two layers and cannot be used in a four-input output without adding a third. Instead, the cyclic doubling construction of~\cite{he2022} forms the five adjacent pairs of the input cycle, labeled symmetrically as
\[
\begin{aligned}
p_1&=(x_1,x_2),& p_5&=(x_4,x_5),\\
p_2&=(x_2,x_3),& p_4&=(x_3,x_4),\\
p_3&=(x_1,x_5),
\end{aligned}
\]
and then the outputs
\[
\begin{aligned}
y_1&=(p_2,p_5),& y_5&=(p_1,p_4),\\
y_2&=(p_3,p_4),& y_4&=(p_2,p_3),\\
y_3&=(p_1,p_5).
\end{aligned}
\]
Each output combines two disjoint pairs covering exactly the four required inputs. Figure~\ref{fig:tradeoff5}(a) shows the resulting structure with $c=5+5=10$ and $l=2$, attaining $C^*(5,2)=10$. Allowing one more layer admits the shared three-input intermediates of Example~\ref{ex:model5} and lowers the optimum to $C^*(5,3)=9$. Thus the two five-input graphs exhibit the first complexity--latency conflict directly.
\end{example}
\begin{widefigure}[t]
\centering
\includegraphics[width=\linewidth]{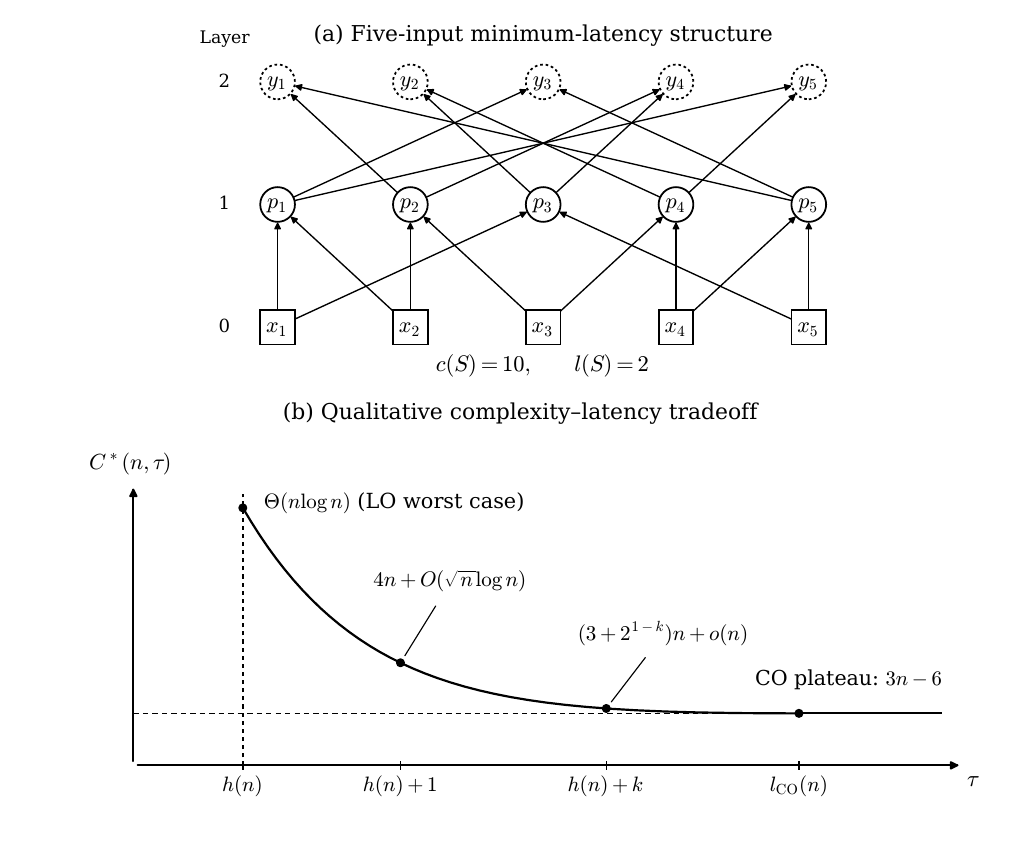}
\caption{Minimum latency at five inputs and the qualitative complexity--latency tradeoff. (a) The symmetric five-input cyclic-doubling structure of~\cite{he2022} has $c(S)=10$ and $l(S)=2$. (b) Schematic of the worst-case $\Theta(n\log n)$ LO boundary along $n=2^d+1$, the linear upper bounds of Theorems~\ref{thm:one} and~\ref{thm:slack}, and the CO plateau $3n-6$. The smooth curve indicates qualitative regimes, not exact finite-size values.}\label{fig:tradeoff5}
\end{widefigure}

\subsection{Main Results}\label{subsec:proposed_bounds}
The three bounds below quantify the effect of a latency allowance and the sharing possible at strict minimum latency. They complement the endpoint characterizations and refine the uniform envelope~\eqref{eq:reference_tradeoff} by exposing how the allowed depth changes the achievable complexity.
\begin{theorem}[One additional layer]\label{thm:one}
For every $n\ge3$, a deterministic construction produces $S_{n,1}\in\cS_n$ with $l(S_{n,1})\le h(n)+1$ and
\begin{equation}\label{eq:one_asymp}
c(S_{n,1})\le4n+O(\sqrt n\log n),\qquad n\to\infty.
\end{equation}
\end{theorem}
Section~\ref{sec:grouped} proves the theorem and gives the finite-size bound $U_1(n)$. Shared local trees act on groups of approximately $\sqrt n$ inputs, and a minimum-latency core combines the group totals.

\begin{theorem}[A fixed latency allowance]\label{thm:slack}
For every fixed integer $k\ge1$, deterministic structures $S_{n,k}\in\cS_n$ exist for all $n\ge3$, satisfy $l(S_{n,k})\le h(n)+k$, and obey
\begin{equation}\label{eq:slack_asymp}
c(S_{n,k})\le(3+2^{1-k})n+o(n),\qquad n\to\infty.
\end{equation}
\end{theorem}
Section~\ref{sec:slack} proves this result by pairing inputs before applying Theorem~\ref{thm:one} and recovering outputs in reverse order. Its finite-size bound is $U_k(n)=3(n-q)+U_1(q)$, where $q$ is the terminal input size in~\eqref{eq:scales}.

\begin{theorem}[Linear complexity at strict minimum latency]\label{thm:strict_min_latency}
For every fixed integer $s\ge1$ and every input size $n$ satisfying
\begin{equation}\label{eq:enh_linear_region}
3\cdot2^s+1\le n\le\left(\frac34+2^{-s-2}\right)2^{h(n)},
\end{equation}
a deterministic construction produces $E_n\in\cS_n$ with $l(E_n)=h(n)$ and
\begin{equation}\label{eq:enh_linear_cost}
c(E_n)\le\bigl(5+2^{1-s}\bigr)n+O_s(\sqrt n\log n),\qquad n\to\infty.
\end{equation}
In particular, $C^*(n,h(n))=\Theta(n)$ throughout each such regime.
\end{theorem}
The construction and proof are given in Section~\ref{subsec:enh_linear}.

Together, Theorems~\ref{thm:one} and~\ref{thm:slack} describe the transition from the $\Theta(n\log n)$ LO boundary along $n=2^d+1$ to linear complexity with one extra layer, followed by a halving of the excess coefficient for each further layer. Theorem~\ref{thm:strict_min_latency} establishes complementary linear regimes at the minimum-latency boundary itself. Section~\ref{sec:enhancement} also constructs explicit four-layer structures at $n=13$ and $14$ that use strictly fewer computation nodes than Algorithm~1 of~\cite{he2022} at minimum latency, showing that Conjecture~1 of~\cite{he2022} does not hold in general.

\section{One Additional Layer: Grouped Construction}\label{sec:grouped}
Requiring every output to meet the strict minimum latency $h(n)$ limits the depth available for reusing intermediate computations: at $n=2^d+1$, this constraint forces $n\log(n-1)$ gates~\cite{he2022}. One additional layer permits a different allocation of the work. We partition the inputs into $g$ groups, use linear-complexity trees for fine-grained sharing within each group, and restrict the minimum-latency core to the $g$ group aggregates. The extra layer is spent at the end, where each output combines its local within-group complement with an outside-group complement shared by its entire group. Choosing both the group size and the group count on the order of $\sqrt n$ reduces the $O(g\log g)$ core cost to a sublinear $O(\sqrt n\log n)$ remainder, while the local modules and final combinations contribute approximately $3n+n=4n$ gates. We first illustrate this three-stage architecture on sixteen inputs before developing the general modules and proving Theorem~\ref{thm:one}.

\subsection{An Illustrative Sixteen-Input Example}\label{subsec:example16}
Figure~\ref{fig:example16_full} shows how local sharing, an intergroup core, and a final combination layer work together in a concrete structure.

\begin{example}[Four groups of four inputs]\label{ex:example16}
For $n=16$, the minimum possible latency is $h(16)=\ceil{\log15}=4$, at which Algorithm~1 of~\cite{he2022} returns $\phi_H(16,4)=62$ nodes. Allowing one extra layer gives a budget of $\tau=5$. Partition $X=\{x_1,\ldots,x_{16}\}$ into $g=4$ groups of size $B=4$, namely $G_i=\{x_{4i-3},\ldots,x_{4i}\}$ for $i\in[4]$, and denote the following grouped structure by $B_{16,1}$.

\emph{Stage 1: local sharing (layers one and two).} In $G_1$, form the disjoint pair aggregates $a_1=(x_1,x_2)$ and $b_1=(x_3,x_4)$ at layer one. Reuse these pairs at layer two to produce the four local three-input complements and the full group total:
\begin{equation}\label{eq:local4_outputs}
\begin{aligned}
L_{1,1}&=(x_2,b_1),& L_{1,2}&=(x_1,b_1),\\
L_{1,3}&=(a_1,x_4),& L_{1,4}&=(a_1,x_3),\\
T_1&=(a_1,b_1).
\end{aligned}
\end{equation}
Each group uses two pair gates followed by five gates, hence seven local gates and $4\cdot7=28$ across all four groups. All group totals $T_i$ and local complements $L_{i,j}$ are ready at layer two.

\emph{Stage 2: intergroup core (layers three and four).} Feed $(T_1,T_2,T_3,T_4)$ into a four-input core. At layer three, form $A_{12}=(T_1,T_2)$ and $B_{34}=(T_3,T_4)$, then at layer four produce the outside-group complements
\begin{equation}\label{eq:core4_outputs}
\begin{aligned}
R_1&=(T_2,B_{34}),& R_2&=(T_1,B_{34}),\\
R_3&=(A_{12},T_4),& R_4&=(A_{12},T_3).
\end{aligned}
\end{equation}
The core uses only six gates, and $R_i$ covers the inputs in the three groups other than $G_i$.

\emph{Stage 3: final combination (layer five).} For each $x_j\in G_i$, create $y_j=(L_{i,j},R_i)$, combining the local complement with the external complement shared by its group. The sixteen final gates join disjoint supports and complete all outputs at layer five. For example, the thick edges in Fig.~\ref{fig:example16_full} trace $E(y_2,B_{16,1})$: $L_{1,2}$ covers $\{x_1,x_3,x_4\}$ and $R_1$ covers $G_2\cup G_3\cup G_4$. Thus
\begin{equation}\label{eq:16cost}
c(B_{16,1})=4\cdot7+6+16=50,\qquad l(B_{16,1})=5=h(16)+1.
\end{equation}
The five layers contain $8,20,2,4,16$ gates, respectively. Compared with the four-layer reference count $\phi_H(16,4)=62$, one extra layer saves twelve gates, while the intergroup core accounts for only six of the fifty gates. Figure~\ref{fig:example16_full} also shows that all sixteen local complements finish at layer two and wait while the core evaluates layers three and four before merging at layer five. The following subsections extend this separation of local and intergroup work to general input sizes.
\end{example}

\begin{widefigure}[t]
\centering
\includegraphics[width=\linewidth]{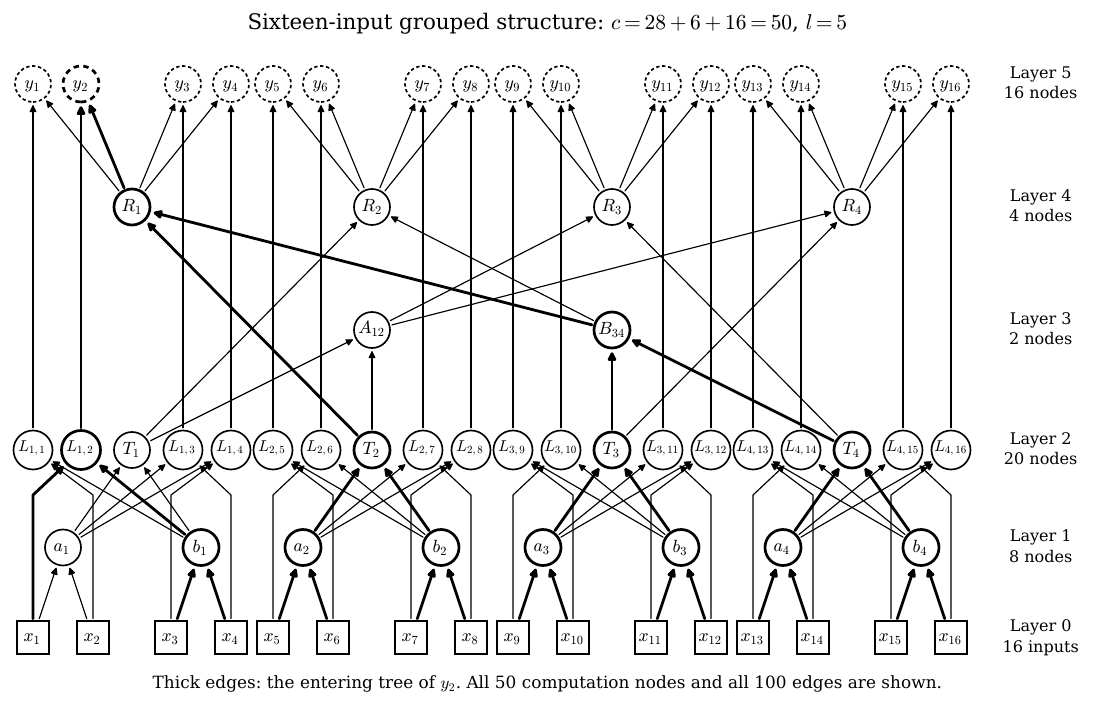}
\caption{The sixteen-input grouped structure: four local modules, a four-input core, and sixteen final gates. All fifty computation nodes and all one hundred directed edges are shown; inputs occupy the bottom layer and outputs the top layer.}\label{fig:example16_full}
\end{widefigure}

\subsection{General Decomposition into Local and External Complements}\label{subsec:group_framework}
In Example~\ref{ex:example16}, all four outputs associated with $G_1$ share the external complement $R_1$. Figure~\ref{fig:framework} generalizes this pattern by separating the contribution specific to an output from the contribution common to its group. For arbitrary $n\ge3$, partition $X$ into $g\ge2$ nonempty groups $G_1,\ldots,G_g$ of sizes $r_i=|G_i|$. For $x_j\in G_i$, the required support splits into the disjoint sets
\begin{equation}\label{eq:group_partition}
X\setminus\{x_j\}
=\bigl(G_i\setminus\{x_j\}\bigr)\mathbin{\dot\cup}\bigl(X\setminus G_i\bigr).
\end{equation}
Following the upward data flow in Fig.~\ref{fig:framework}, each nonsingleton group first enters a local sharing module that produces its full aggregate $T_i$, supported on $G_i$, and all $r_i$ local complements $L_{i,j}$, supported on $G_i\setminus\{x_j\}$. A singleton group $G_i=\{x_j\}$ requires no local gates and supplies $T_i=x_j$ directly. The intergroup core then takes $(T_1,\ldots,T_g)$ as its inputs and produces the external complements $R_1,\ldots,R_g$, where $R_i$ aggregates $X\setminus G_i$. Thus all outputs in $G_i$ reuse the same $R_i$, and each nonsingleton group's outputs are completed by one final layer:
\begin{equation}\label{eq:final_merge}
y_j=(L_{i,j},R_i),\qquad x_j\in G_i.
\end{equation}
For a singleton group, $y_j=R_i$ directly, so no final gate is needed. Such a group can arise when $n$ is not a multiple of the chosen group capacity.

\begin{widefigure}[t]
\centering
\includegraphics[width=0.94\linewidth]{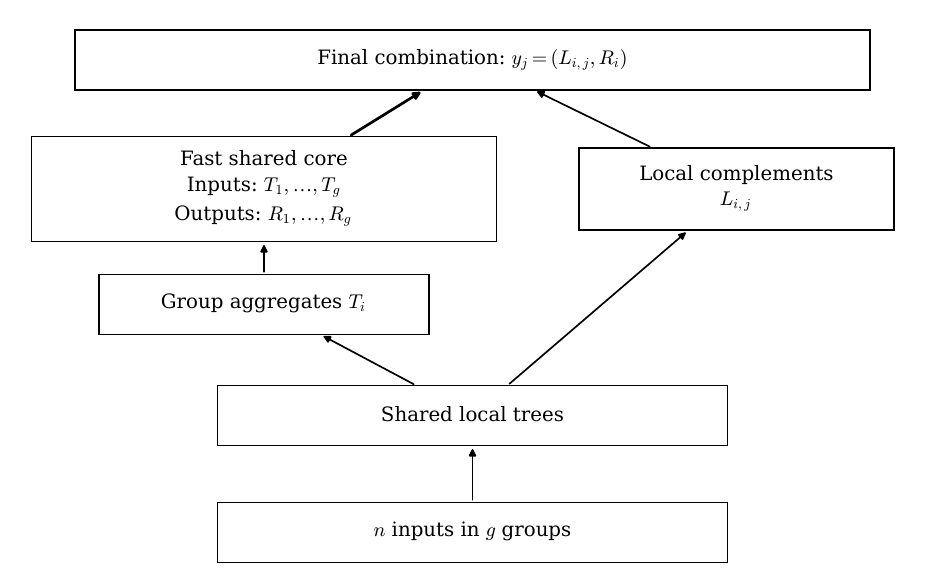}
\caption{Grouped construction. Each local module supplies its total $T_i$ and local complements $L_{i,j}$. The core computes $R_i$ from the other group totals. The two branches meet at $y_j$; singleton groups use $R_i$ directly. Data flow is drawn upward from the input groups to the outputs.}\label{fig:framework}
\end{widefigure}

Two parallel paths in Fig.~\ref{fig:framework} meet at each final gate: the core path passes through the other groups' totals and $R_i$, whereas the local path passes through $L_{i,j}$. To finish within $h(n)+1$ layers, both branches must reach this gate by layer $h(n)$. Each local module must therefore expose $T_i$ early enough to leave time for the core, while completing all its local complements with a linear number of gates. Sections~\ref{subsec:local} and~\ref{subsec:core} construct modules with these timing and complexity properties. We measure each standalone module's depth from inputs available at time zero and use \eqref{eq:height} to substitute their actual arrival times when the modules are connected.

\subsection{An Optimal Local Sharing Module}\label{sec:modules}\label{subsec:local}
A single balanced binary tree can provide both the fast total and all the local complements by reusing its subtree aggregates in two conceptual passes. An upward pass aggregates the inputs toward the root; a downward pass supplies each subtree with the aggregate of everything outside it. At a leaf, this outside-subtree aggregate is exactly the desired local complement. These passes describe dependencies in the DAG, whose gates evaluate in parallel as soon as their two operands are ready.

For $r\ge2$ formal inputs $z_1,\ldots,z_r$, recursively split every consecutive block of size $m\ge2$ into blocks of sizes $\floor{m/2}$ and $\ceil{m/2}$. The resulting full binary tree has height at most $\ceil{\log r}$. In the upward pass, let $T(u)$ aggregate the inputs in the subtree rooted at $u$. Its two child aggregates determine
\begin{equation}\label{eq:local_up}
T(u)=\bigl(T(u_L),T(u_R)\bigr),\qquad T(z_j)=z_j.
\end{equation}
The $r-1$ internal tree nodes thus produce all subtree aggregates, with the full total $T$ available at the root within $\ceil{\log r}$ layers. For the downward pass, associate with each nonroot node $u$ an aggregate $F(u)$ of all inputs outside its subtree. At a child of the root, these inputs are precisely those in the sibling subtree, so the downward pass starts by reusing upward nodes with zero new gates:
\begin{equation}\label{eq:local_root}
F(u_L)=T(u_R),\qquad F(u_R)=T(u_L).
\end{equation}
At a nonroot internal node $u$, the inputs outside the subtree of $u_L$ divide into those outside $u$ and those in its sibling child $u_R$, with the symmetric decomposition for $u_R$. These two disjoint decompositions require just two new gates:
\begin{equation}\label{eq:local_down}
\begin{aligned}
F(u_L)&=\bigl(F(u),T(u_R)\bigr),\\
F(u_R)&=\bigl(F(u),T(u_L)\bigr).
\end{aligned}
\end{equation}
Continuing to the leaves yields $L_j=F(z_j)$, and every gate in both passes combines disjoint supports.

For $r=4$ in group $G_1$ of Example~\ref{ex:example16}, the upward pass forms $a_1,b_1$ at layer one and the root total $T_1$ at layer two, using $r-1=3$ gates. The root-child reuse in \eqref{eq:local_root} sets $F(a_1)=b_1$ and $F(b_1)=a_1$ with zero new gates; one level down, \eqref{eq:local_down} creates the same four leaf-complement gates as in \eqref{eq:local4_outputs} alongside $T_1$ at layer two, giving $3(4)-5=7$ gates within $\ceil{\log4}=2$ layers as shown in Fig.~\ref{fig:example16_full}.

The following lemma establishes that this upward-downward tree uses the minimum possible number of gates among modules producing both the total and all $r$ complements, while delivering the total at minimum binary-tree depth.

\begin{lemma}[Local complexity and arrival times]\label{lem:local}
For $r\ge2$, the minimum number of gates needed to produce the total and all $r$ complements is $3r-5$. The preceding module attains this value and satisfies
\begin{equation}\label{eq:local_guarantee}
\begin{aligned}
c_{\Local}(r)&=3r-5,\\
\htn(T)&\le\ceil{\log r},\qquad
\max_j\htn(L_j)\le2\ceil{\log r}-2.
\end{aligned}
\end{equation}
\end{lemma}
\begin{proof}
The upward tree has $r-1$ gates, while the root propagation in \eqref{eq:local_root} uses no gate and each of the other $r-2$ internal tree nodes contributes two gates in \eqref{eq:local_down}. The total is therefore $(r-1)+2(r-2)=3r-5$. For $r\ge3$, the total depends on every input and cannot be an ancestor of a complement; removing it and all unused gates leaves an all-but-one structure with at least $3r-6$ gates~\cite{he2022}. Hence every local module needs at least $3r-5$ gates. At $r=2$, the direct complements and the single gate for the total attain the same formula.

Put $a=\ceil{\log r}$. The total has height at most $a$. Consider distinct leaves $z_i,z_j$ at tree depths $d_i,d_j$, and let their least common ancestor have depth $t$, measured from the root. The dependency path from $z_i$ to $L_j$ has length
\begin{equation}\label{eq:local_path}
\begin{cases}
d_i+d_j-2,&t=0,\\
d_i+d_j-2t-1,&t\ge1.
\end{cases}
\end{equation}
For $t=0$, the path contains $d_i-1$ upward gates and $d_j-1$ downward gates, with the root crossing supplied by the direct reuse in \eqref{eq:local_root}. For $t\ge1$, the upward and downward parts have lengths $d_i-t-1$ and $d_j-t-1$, and one gate joins the sibling aggregate to the external aggregate of the common ancestor. Since $d_i,d_j\le a$, both cases are at most $2a-2$.
\end{proof}

For $r\ge3$, computing the complements alone requires at least $3r-6$ gates~\cite{he2022}, so Lemma~\ref{lem:local} shows that exposing the total costs only one additional gate; the same one-gate increment holds for $r=2$. The total arrives within $\ceil{\log r}$ layers, the minimum depth of a binary tree on $r$ leaves, providing the earliest possible input to the intergroup core. The local complements may traverse both upward and downward portions of the tree and take up to $2\ceil{\log r}-2$ layers; with the group sizes selected in Section~\ref{subsec:group_latency_selection}, this is at most $h(n)-2$, leaving room for the core path to finish before the final combination.

\subsection{A Minimum-Latency Core}\label{sec:core}\label{subsec:core}
The intergroup core operates on $q\ge2$ formal inputs $z_1,\ldots,z_q$ and recursively returns an auxiliary total $T$ alongside the complements $R_1,\ldots,R_q$. To see why the total is needed in a recursive split with $q\ge4$, partition the inputs into halves of sizes $q_L=\floor{q/2}$ and $q_R=\ceil{q/2}$. The complement of an input in the left half combines its complement within that half, $R_j^L$, with the entire right-half total $T_R$, and the right half is treated symmetrically. Internal recursive calls must therefore retain both child totals, although the outermost call can omit its own total after completing all complements.

Balanced halving alone does not always meet the minimum complement depth. For $q=5$, Example~\ref{ex:tradeoff5} and Fig.~\ref{fig:tradeoff5}(a) give $h(5)=2$, whereas a $2+3$ split needs two layers just to form the three-input total and a third layer to merge it with a left-half complement. Cyclic doubling instead forms five pairs and then five four-input complements, using ten gates in two layers. More generally, at $q=2^d+1$ with $d\ge2$, the larger half has $2^{d-1}+1$ inputs and requires $d$ layers for its total, pushing the merged complements to $d+1$ layers. We handle every boundary size $q=2^d+1$, $d\ge1$, directly by cyclic doubling~\cite{he2022}; every remaining recursive split then satisfies $q\le2^{h(q)}$, with both halves of size at most $2^{h(q)-1}$.

The construction begins at $q=2$ with the direct-complement convention of Section~\ref{subsec:structure_model} and the single total gate $T=(z_1,z_2)$. For $q=2^d+1$, $d\ge1$, use indices modulo $q$ and set
\begin{equation}\label{eq:cyclic}
\begin{aligned}
v_i^{(0)}&=z_i,\\
v_i^{(t+1)}&=\bigl(v_i^{(t)},v_{i+2^t}^{(t)}\bigr),\qquad 0\le t<d.
\end{aligned}
\end{equation}
At level $t$, $v_i^{(t)}$ covers $2^t$ consecutive cyclic inputs. Each gate joins two disjoint intervals because $2^{t+1}\le q-1$, and the resulting complements and total are
\begin{equation}\label{eq:cyclic_outputs}
R_i=v_{i+1}^{(d)},\qquad T=(z_1,R_1).
\end{equation}
For all remaining $q\ge4$, split the ordered inputs into halves of sizes $q_L=\floor{q/2}$ and $q_R=\ceil{q/2}$. Recursively obtain their totals $T_L,T_R$ and complements $R_j^L,R_j^R$, retaining the original indices. Then create
\begin{equation}\label{eq:core_split}
\begin{aligned}
R_j&=\bigl(R_j^L,T_R\bigr),&&1\le j\le q_L,\\
R_j&=\bigl(T_L,R_j^R\bigr),&&q_L<j\le q,\\
T&=(T_L,T_R).
\end{aligned}
\end{equation}
The outermost core retains only the complements, whereas auxiliary totals inside the recursion remain wherever they feed an output.

For the $q=4$ core in Example~\ref{ex:example16}, splitting $(T_1,T_2,T_3,T_4)$ into the two base pairs $(T_1,T_2)$ and $(T_3,T_4)$ produces child totals $A_{12},B_{34}$ at relative depth one and direct child complements at relative depth zero, which reuse group totals already available at layer two. Equation~\eqref{eq:core_split} then produces the four complements in \eqref{eq:core4_outputs}; omitting the outer total $(A_{12},B_{34})$ leaves $4\ceil{\log4}-2=6$ gates in $h(4)=2$ relative layers, namely layers three and four of Fig.~\ref{fig:example16_full}.

The next lemma verifies that the complements attain the exact minimum latency $h(q)$ and that their gate count is at most $q\ceil{\log q}-2$.

\begin{lemma}[Core complexity and latency]\label{lem:core}
The core is valid. With the auxiliary total retained, its recursive gate count obeys $Q(q)\le q\ceil{\log q}-1$, and $\htn(T)\le\ceil{\log q}$. Retaining only the complements gives
\begin{equation}\label{eq:core_guarantee}
c_{\Core}(q)\le q\ceil{\log q}-2,\qquad
\max_j\htn(R_j)=h(q).
\end{equation}
\end{lemma}
\begin{proof}
Each complement excludes its designated input, each total covers every input of its recursive subproblem, and all predecessor supports are disjoint. These properties hold in the base and cyclic cases and are preserved by \eqref{eq:core_split}, establishing validity.

For the count, the base has $Q(2)=1$, the cyclic case has $Q(q)=qd+1$ for $q=2^d+1$, and the split case satisfies
\begin{equation}\label{eq:core_count_recur}
Q(q)=Q(q_L)+Q(q_R)+q+1.
\end{equation}
If $a=\ceil{\log q}$, both child sizes in the split case are at most $2^{a-1}$. Induction bounds the right-hand side by
$q_L(a-1)-1+q_R(a-1)-1+q+1=qa-1$.
In the cyclic case, $a=d+1$ and $qd+1\le qa-1$. Removing the outer total saves at least one gate and gives the stated complement-count bound.

The base has complement depth zero and total depth one, while the cyclic case has complement depth $d=h(q)$ and total depth $d+1=\ceil{\log q}$. In the split case put $H=h(q)$. The boundary $q=2^H+1$ is handled by the cyclic case, so $q\le2^H$ and both child sizes are at most $2^{H-1}$. By induction their totals and complements are available within $H-1$ layers, and \eqref{eq:core_split} produces all current complements within $H$ layers. The total also satisfies
\[
\htn(T)\le1+\max\{\ceil{\log q_L},\ceil{\log q_R}\}=\ceil{\log q}.
\]
An entering tree for a complement has $q-1$ leaves, requiring at least $h(q)$ layers, so the complement latency is exactly $h(q)$.
\end{proof}

The gate bound in Lemma~\ref{lem:core} is superlinear in $q$, but the grouped construction applies it only to $q=g$ group totals rather than to all $n$ original inputs. The two predecessors of the omitted outer total remain in the core, a property used in Section~\ref{subsec:enh_linear} to restore a fast full aggregate with one gate. We now choose the group size so that this core and the local module of Lemma~\ref{lem:local} meet the same final-layer deadline.

\subsection{Group Size and the Proof of Theorem~\ref{thm:one}}\label{subsec:group_latency_selection}\label{subsec:group_cost_proof}
The arrival bounds of Lemmas~\ref{lem:local} and~\ref{lem:core} determine the group capacity. With at most $2^b$ inputs per group, group totals arrive by layer $b$, local complements by layer $2b-2$, and core outputs by layer $b+h(g)$. The final merge in \eqref{eq:final_merge} therefore meets the budget $h(n)+1$ whenever $\max\{2b-2,\,b+h(g)\}\le h(n)$. Choosing $b=\floor{h(n)/2}$ balances the two branches within this budget, as the rounding calculation below verifies, while the power-of-two capacity avoids ceiling losses in $\ceil{\log r_i}$ for full groups.

For $n\ge4$, take consecutive groups of maximum size $B=2^b$, with the final group possibly smaller, where
\begin{equation}\label{eq:free_group_params}
b=\floor{h(n)/2},\qquad B=2^b,\qquad g=\ceil{n/B}.
\end{equation}
Denote the resulting structure by $B_{n,1}$, with $B_{3,1}$ given by the three two-input complements. The modules supply
\begin{equation}\label{eq:interfaces}
\supp(T_i)=G_i,\qquad \supp(L_{i,j})=G_i\setminus\{x_j\},\qquad
\supp(R_i)=X\setminus G_i.
\end{equation}
The local modules and core have disjoint predecessor supports, and each final gate in a nonsingleton group joins the two disjoint parts of \eqref{eq:group_partition}. Thus \eqref{eq:disjoint} and the prescribed output supports in \eqref{eq:interfaces} give $B_{n,1}\in\cS_n$.

By Lemma~\ref{lem:local}, all group totals are available by time $b$ and all local complements by time $2b-2$, while Lemma~\ref{lem:core} places the external complements by time $b+h(g)$. Consequently,
\begin{equation}\label{eq:group_latency}
l(B_{n,1})\le\max\{2b-2,\ b+h(g)\}+1.
\end{equation}
Since $g=\ceil{n/2^b}=\floor{(n-1)/2^b}+1$ and $n-1\le2^{h(n)}$, the rounding identity gives
\begin{equation}\label{eq:group_rounding}
g-1=\floor{\frac{n-1}{2^b}}\le2^{h(n)-b}
\end{equation}
Since $h(g)=\ceil{\log(g-1)}$, taking the ceiling of the logarithm yields $h(g)\le h(n)-b$; this also covers $g=2$, where $h(2)=0$. Hence $b+h(g)\le h(n)$, while the choice of $b$ gives $2b-2\le h(n)-2$, and therefore
\begin{equation}\label{eq:group_depth_end}
l(B_{n,1})\le h(n)+1.
\end{equation}

Let $\sigma_B\in\{0,1\}$ count singleton groups. Each of the $g-\sigma_B$ nonsingleton groups contributes $3r_i-5$ local gates and $r_i$ final gates, totaling $4r_i-5$. These groups contain $n-\sigma_B$ inputs, while a singleton contributes neither local nor final gates. Summing their contributions gives
\begin{equation}\label{eq:local_sum}
\sum_{i:r_i\ge2}(4r_i-5)=4n-5g+\sigma_B.
\end{equation}
Here $4(n-\sigma_B)-5(g-\sigma_B)=4n-5g+\sigma_B$, which explains the singleton correction. Adding the core bound gives the finite-size guarantee
\begin{equation}\label{eq:group_finite_bound}
c(B_{n,1})\le4n+g(\ceil{\log g}-5)+\sigma_B-2=:U_1(n),
\end{equation}
with $U_1(2)=0$ and $U_1(3)=3$. This is a closed-form analytic envelope. The selected scales obey
\begin{equation}\label{eq:group_scale}
B=\Theta(\sqrt n),\qquad g=\Theta(\sqrt n),
\end{equation}
and therefore $U_1(n)=4n+O(\sqrt n\log n)$. Together with \eqref{eq:group_depth_end}, this proves Theorem~\ref{thm:one}.

The leading $4n$ term accounts for approximately $3n$ gates of local within-group sharing and $n$ final combination gates. The core acts on only $\Theta(\sqrt n)$ group totals, so its contribution is the lower-order $O(\sqrt n\log n)$ term. More concretely, whenever $g\le32$, the correction $g(\ceil{\log g}-5)$ in \eqref{eq:group_finite_bound} is nonpositive and $\sigma_B-2\le-1$, giving $c(B_{n,1})\le U_1(n)<4n$.

At $n=16$, where $h(16)=4$, \eqref{eq:free_group_params} selects $b=2$, $B=4$, and $g=4$ with $\sigma_B=0$, recovering the groups in Example~\ref{ex:example16}. The local complements arrive at layer $2b-2=2$ and the core finishes at layer $b+h(4)=4$, matching the two-layer local slack in Fig.~\ref{fig:example16_full}; the closed-form envelope $U_1(16)=64+4(2-5)+0-2=50$ equals the realized count $c(B_{16,1})=50$ exactly.

\section{Fixed Latency Slack: Pairing and Output Recovery}\label{sec:slack}
The grouped construction of Section~\ref{sec:grouped} has leading cost $4n$: each input still participates in local complement sharing, costing approximately $3n$ gates overall, and a separate final merge, costing approximately $n$. Further latency allowance lets us reduce the number of inputs presented to this construction. Pairing consecutive interfaces replaces two interfaces by one using one aggregation gate at the bottom and two output-recovery gates at the top, allocating three gates per eliminated interface. Repeating this step confines the slope-four grouped construction to a progressively smaller terminal problem and moves the overall coefficient toward the universal lower-bound slope three. Although aggregation and recovery add two outer layers, halving the interface count saves at least one layer in the minimum latency of the inner problem, so each round consumes at most one net layer of allowance. We first illustrate a single pairing round on thirty-two inputs using $B_{16,1}$ from Example~\ref{ex:example16}, and then establish the general multi-round transformation and Theorem~\ref{thm:slack}.

\subsection{An Illustrative Thirty-Two-Input Example}\label{subsec:example32}
The three-stage upward flow in Fig.~\ref{fig:pair_lift}(a) reuses the complete sixteen-input structure of Section~\ref{subsec:example16}, with pair aggregation below it and output recovery above it.

\begin{example}[One pairing round on thirty-two inputs]\label{ex:pair32}
For $n=32$, the minimum possible latency is $h(32)=\ceil{\log31}=5$, at which Algorithm~1 of~\cite{he2022} returns the reference count $\phi_H(32,5)=158$. Direct grouping with one extra layer gives $B_{32,1}$ with $110$ gates in six layers: eight four-input local modules contribute $8\cdot7=56$ gates, the eight-input core contributes $22$, and the final layer contributes $32$. We now allow one further layer, giving $\tau=7=h(32)+2$ and $k=2$, and denote the resulting structure by $S_{32,2}$.

\emph{Stage 1: pairing (layer one).} Form sixteen two-input aggregates from consecutive original inputs:
\begin{equation}\label{eq:pair32_aggregate}
z_i=(x_{2i-1},x_{2i}),\qquad i\in[16],
\end{equation}
These sixteen gates supply the formal inputs for the next stage.

\emph{Stage 2: terminal grouped structure (layers two through six).} Apply the fifty-gate structure $B_{16,1}$ of Example~\ref{ex:example16} and Fig.~\ref{fig:example16_full} to $z_1,\ldots,z_{16}$. Its five relative layers now occupy layers two through six, and each output $w_i$ excludes the entire original-input pair represented by $z_i$:
\begin{equation}\label{eq:pair32_support}
\supp(w_i)=X\setminus\{x_{2i-1},x_{2i}\}.
\end{equation}

\emph{Stage 3: output recovery (layer seven).} The retained-input bypass in Fig.~\ref{fig:pair_lift}(a) keeps the original inputs available while the terminal structure is evaluated. Append the partner of each excluded input to its pair-complement using thirty-two recovery gates:
\begin{equation}\label{eq:pair32_restore}
y_{2i-1}=(x_{2i},w_i),\qquad y_{2i}=(x_{2i-1},w_i).
\end{equation}
Figure~\ref{fig:pair_lift}(b) shows this rule for the first pair. The aggregate $z_1=(x_1,x_2)$ supplies both inputs together to the complements of the other pairs, whereas $w_1$, supported on $\{x_3,\ldots,x_{32}\}$, is shared by the two recovery gates. Appending $x_2$ produces $y_1$, and appending $x_1$ produces $y_2$.

The three stages use $16$, $50$, and $32$ gates and have depths one, five, and one, respectively. Hence
\begin{equation}\label{eq:pair32_performance}
c(S_{32,2})=98,\qquad l(S_{32,2})=7=h(32)+2.
\end{equation}
Thus $16+32=48$ outer gates around the fifty-gate $B_{16,1}$ replace the $110$-gate direct grouped structure, saving twelve gates. The latency rises from six to seven layers because the terminal $B_{16,1}$ takes five layers and the two outer stages add one layer each.
\end{example}

\begin{widefigure}[t]
\centering
\includegraphics[width=\linewidth]{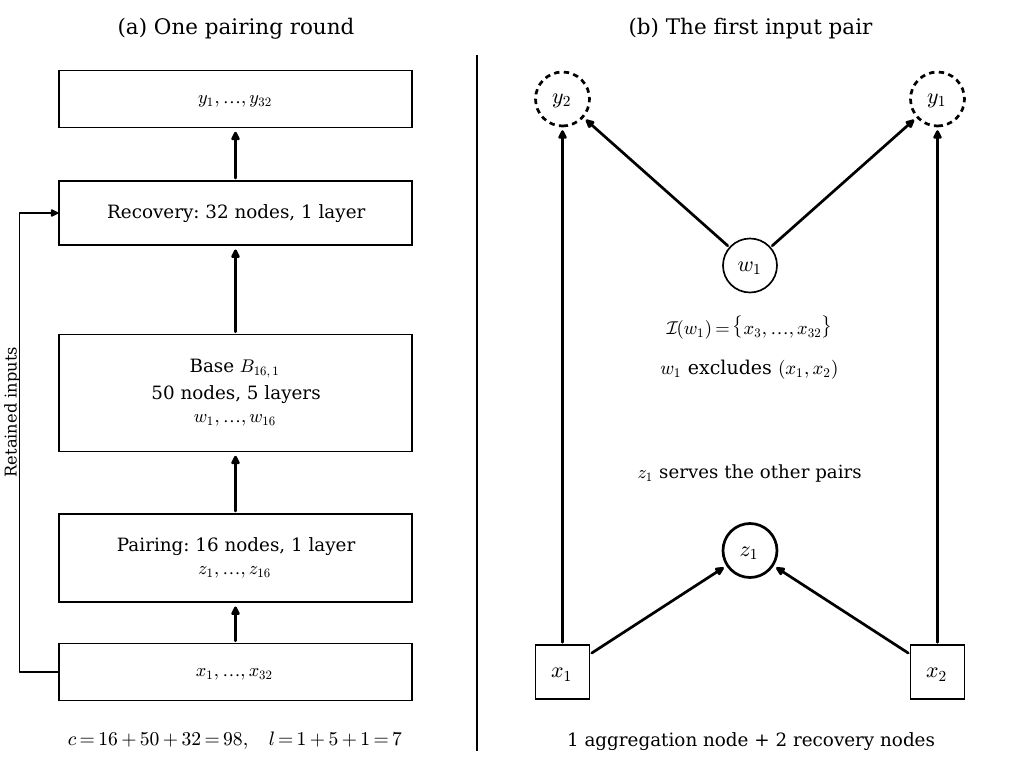}
\caption{One pairing round for thirty-two inputs. Sixteen pair aggregates feed $B_{16,1}$, and thirty-two recovery gates generate the original outputs. The two outputs of a pair share the same core complement $w_i$ and append different partner inputs.}\label{fig:pair_lift}
\end{widefigure}

\subsection{Iterated Pairing and Reverse Output Recovery}\label{subsec:pairing}
The same rule applies repeatedly for arbitrary $n\ge3$ and prescribed integer allowance $k\ge1$. At the start of round $r$, an interface is a node representing one block of original inputs; the supports of the $m=n_r$ current interfaces partition $X$ into pairwise disjoint blocks. As in Fig.~\ref{fig:pair_lift}(b), two such interfaces can be represented by their aggregate while their shared complement is computed. When $m\ge4$, pair consecutive interfaces and create
\begin{equation}\label{eq:pair}
z_i=(u_i,v_i).
\end{equation}
There are $\floor{m/2}$ pairs. If the interface count $m$ is odd, carry its last unpaired interface directly into the next round without a new gate, leaving $\ceil{m/2}$ interfaces whose supports still partition $X$.

Perform at most $k-1$ rounds, stopping either when this allowance is exhausted or when at most three interfaces remain. If $\ell$ rounds are performed, then $0\le\ell\le k-1$ and
\begin{equation}\label{eq:scales}
n_0=n,\qquad n_{r+1}=\ceil{n_r/2},\qquad
q=n_\ell=\ceil{n/2^\ell}\ge2.
\end{equation}
The small terminal problems explain this stopping rule: $B_{2,1}$ consists of direct cross-connections with zero gates, while $B_{3,1}$ consists of three two-input complements. Both attain the minimum complexity $3q-6$ at the minimum latency $h(q)$, so further pairing offers no complexity benefit.

Apply $B_{q,1}$ to the terminal interfaces, then recover earlier complements in reverse order, from round $\ell-1$ down to round zero. In the local recovery rule of Fig.~\ref{fig:pair_lift}(b), $w_i$ is the available complement of $z_i=(u_i,v_i)$ and excludes both original-input blocks $\supp(u_i)$ and $\supp(v_i)$. Adjoining the partner interface therefore gives
\begin{equation}\label{eq:restore}
y_{u_i}=(v_i,w_i),\qquad y_{v_i}=(u_i,w_i).
\end{equation}
The complement of any unpaired interface is already available and is reused directly with zero new gates. After $\ell$ reverse steps, with the default merging of identical input-labeled subtrees and pruning of unused nodes, this procedure produces $S_{n,k}$ on the original inputs. In particular, $k=1$ gives $\ell=0$ and $S_{n,1}=B_{n,1}$.

\subsection{Proof of Theorem~\ref{thm:slack}}\label{subsec:slack_proof}
We establish that reverse recovery gives the required all-but-one supports, that the total latency is at most $h(n)+k$, and that a telescoping gate bound yields the asymptotic coefficient $3+2^{1-k}$.

At the terminal level, $B_{q,1}$ produces the complement of each terminal interface's block. Suppose that these complements have already been recovered for a given level. For a paired interface $z_i=(u_i,v_i)$, the support of $w_i$ is $X\setminus\bigl(\supp(u_i)\cup\supp(v_i)\bigr)$ and is disjoint from both partner blocks. Thus $(v_i,w_i)$ in \eqref{eq:restore} excludes precisely $\supp(u_i)$, while $(u_i,w_i)$ excludes precisely $\supp(v_i)$; the complement of an unpaired interface remains exact without a new gate. Induction through the reverse rounds restores all original-input complements, and \eqref{eq:disjoint} gives $S_{n,k}\in\cS_n$.

For the latency, iterating the ceiling recurrence in \eqref{eq:scales} gives $q=\ceil{n/2^\ell}$. When $\ell=0$, $h(q)=h(n)$. When $\ell\ge1$, the last pairing round starts with $n_{\ell-1}\ge4$ interfaces, so $n-1\ge3\cdot2^{\ell-1}$ and $h(n)\ge\ell+1$. Combining $n-1\le2^{h(n)}$ with the rounding identity yields
\begin{equation}\label{eq:terminal_minimum_depth}
q-1=\floor{\frac{n-1}{2^\ell}}\le2^{h(n)-\ell},\qquad h(q)\le h(n)-\ell.
\end{equation}
The second inequality uses $h(q)=\ceil{\log(q-1)}$ and the integer exponent $h(n)-\ell$; it also covers $q=2$, where $h(2)=0<h(n)-\ell$. All terminal interfaces arrive within $\ell$ layers, $B_{q,1}$ adds at most $h(q)+1$ relative layers, and reverse recovery adds at most $\ell$ more. Since $\ell\le k-1$,
\begin{equation}\label{eq:slack_delay}
l(S_{n,k})\le h(q)+1+2\ell\le h(n)+\ell+1\le h(n)+k.
\end{equation}
This explains the net allowance of at most one layer per round: the two outer layers are offset by at least one layer saved in the inner problem.

For the gate count, round $r$ forms $\floor{n_r/2}=n_r-\ceil{n_r/2}=n_r-n_{r+1}$ pairs, whether $n_r$ is even or odd. Each pair contributes one aggregation gate and two recovery gates, while an unpaired interface contributes none. Summing these contributions telescopes to
\begin{equation}\label{eq:telescope}
3\sum_{r=0}^{\ell-1}(n_r-n_{r+1})=3(n-q).
\end{equation}
Adding the terminal structure gives the finite-size guarantee
\begin{equation}\label{eq:lift_terminal_cost}
c(S_{n,k})\le3(n-q)+c(B_{q,1})\le3(n-q)+U_1(q)=:U_k(n).
\end{equation}
For fixed $k$ and sufficiently large $n$, all $k-1$ rounds are executed and $q=\ceil{n/2^{k-1}}$. Applying Theorem~\ref{thm:one} gives
\begin{equation}\label{eq:slack_asymp_proof}
\begin{aligned}
c(S_{n,k})
&\le3(n-q)+4q+O(\sqrt q\log q)\\
&=3n+q+O(\sqrt q\log q)\\
&=(3+2^{1-k})n+O_k(\sqrt n\log n)\\
&=(3+2^{1-k})n+o(n).
\end{aligned}
\end{equation}
The subscript in $O_k$ records the fixed allowance $k$, completing the proof of Theorem~\ref{thm:slack}.

In \eqref{eq:lift_terminal_cost}, pairing and recovery handle the $n-q$ eliminated interfaces at the asymptotically optimal slope three, while the slope-four grouped construction acts on only $q$ terminal interfaces. Since $q\approx n/2^{k-1}$ for fixed $k$ and large $n$, each additional layer of allowance halves the excess coefficient $2^{1-k}$ above three. For $n=32$, where $h(32)=5$ and $\phi_H(32,5)=158$, allowances $k=1,2,3$ use terminal structures $B_{32,1},B_{16,1},B_{8,1}$ and give latencies $6,7,8$, respectively. Their gate counts are $110$, $3(32-16)+50=98$ as in Example~\ref{ex:pair32}, and $3(32-8)+18=90=3(32)-6$, so two pairing rounds already attain the unconstrained minimum.

\section{Enhanced Constructions by Output-Branch Fusion}\label{sec:enhancement}
The grouped and paired constructions of Sections~\ref{sec:grouped} and~\ref{sec:slack} use a completed intergroup core: local complements are combined with its output roots after those roots are available. Their general latency guarantees therefore reserve a final connection layer. To reach the strict minimum latency $\tau=h(n)$ over further input ranges, we open each core output root $R_i$ and use the unequal depths of its two predecessors. A local complement can enter the shallower branch while the deeper branch is still being evaluated, saving the final layer on the core path; we call this operation \emph{output-branch fusion}. We first illustrate a seven-input asymmetric core and its four-layer fusion on thirteen and fourteen inputs in Section~\ref{subsec:fusion_examples}; Sections~\ref{subsec:enh_fusion}, \ref{subsec:enh_core}, and~\ref{subsec:enh_linear} then develop the general fusion rule, the two-cycle core family, and linear complexity at strict minimum latency, respectively.

\subsection{A Seven-Input Core and Fusion for 13 and 14 Inputs}\label{subsec:fusion_examples}
\begin{figure}[!htb]
\centering
\ifCLASSOPTIONonecolumn
\includegraphics[width=0.56\linewidth]{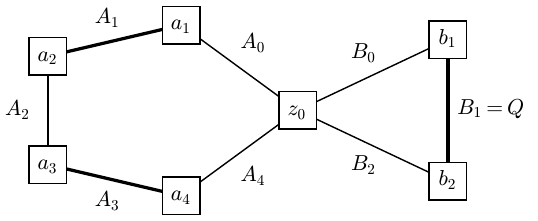}
\else
\includegraphics[width=0.95\linewidth]{figures/input_cycles.pdf}
\fi
\caption{Input cycles of $K_1$. The three bold edges cover all inputs except $z_0$. The right cycle supplies $Q=B_1$ in layer one. Merging the two bold edge results on the left gives $P=(A_1,A_3)$ in layer two.}\label{fig:input_cycles}
\end{figure}

The seven-input core $K_1$ uses the two cycles in Fig.~\ref{fig:input_cycles}, which meet only at $z_0$. Each edge represents a binary operation on its endpoints. For any input to be excluded, three disjoint edges cover the other six inputs. Merging two of the three edge results produces a four-input branch one layer after the remaining two-input branch is ready. We choose these merges so that several outputs can share each four-input branch.

\emph{Layer one.} Compute the five adjacent pairs $A_0,\ldots,A_4$ on $(z_0,a_1,a_2,a_3,a_4)$ and the three pairs $B_0,B_1,B_2$ on $(z_0,b_1,b_2)$. The edges incident to $z_0$ give $A_0=(z_0,a_1)$, $A_4=(a_4,z_0)$, $B_0=(z_0,b_1)$, and $B_2=(b_2,z_0)$. The remaining right edge gives $Q=B_1=(b_1,b_2)$.

\emph{Layer two.} For the output excluding $z_0$, merge $A_1=(a_1,a_2)$ and $A_3=(a_3,a_4)$ to form $P=(A_1,A_3)$. The outputs excluding $b_1$ and $b_2$ also use $P$. To exclude $a_1,a_2,a_3,a_4$, respectively, the required pairs of left edges are $\{A_2,A_4\}$, $\{A_3,A_0\}$, $\{A_4,A_1\}$, and $\{A_0,A_2\}$. Each contains exactly one of $A_0$ and $A_4$. Thus all four outputs can use the two shared results
\[
D_0=(A_0,Q),\qquad D_4=(A_4,Q).
\]

\emph{Layer three.} Combining each shared result with the remaining pair gives the seven outputs in Fig.~\ref{fig:shared_core7},
\[
\begin{aligned}
R_0&=(P,Q),& R_1&=(D_4,A_2),\\
R_2&=(D_0,A_3),& R_3&=(D_4,A_1),\\
R_4&=(D_0,A_2),& R_5&=(P,B_2),\\
R_6&=(P,B_0).
\end{aligned}
\]
Every merge has disjoint predecessor supports, and each output excludes exactly its designated input. The core $K_1$ uses $8+3+7=18$ computation nodes in $3=h(7)$ layers. At every output, the two predecessors have heights one and two. We use this one-layer difference to incorporate a local complement.

\begin{widefigure}[!htb]
\centering
\includegraphics[width=0.78\linewidth]{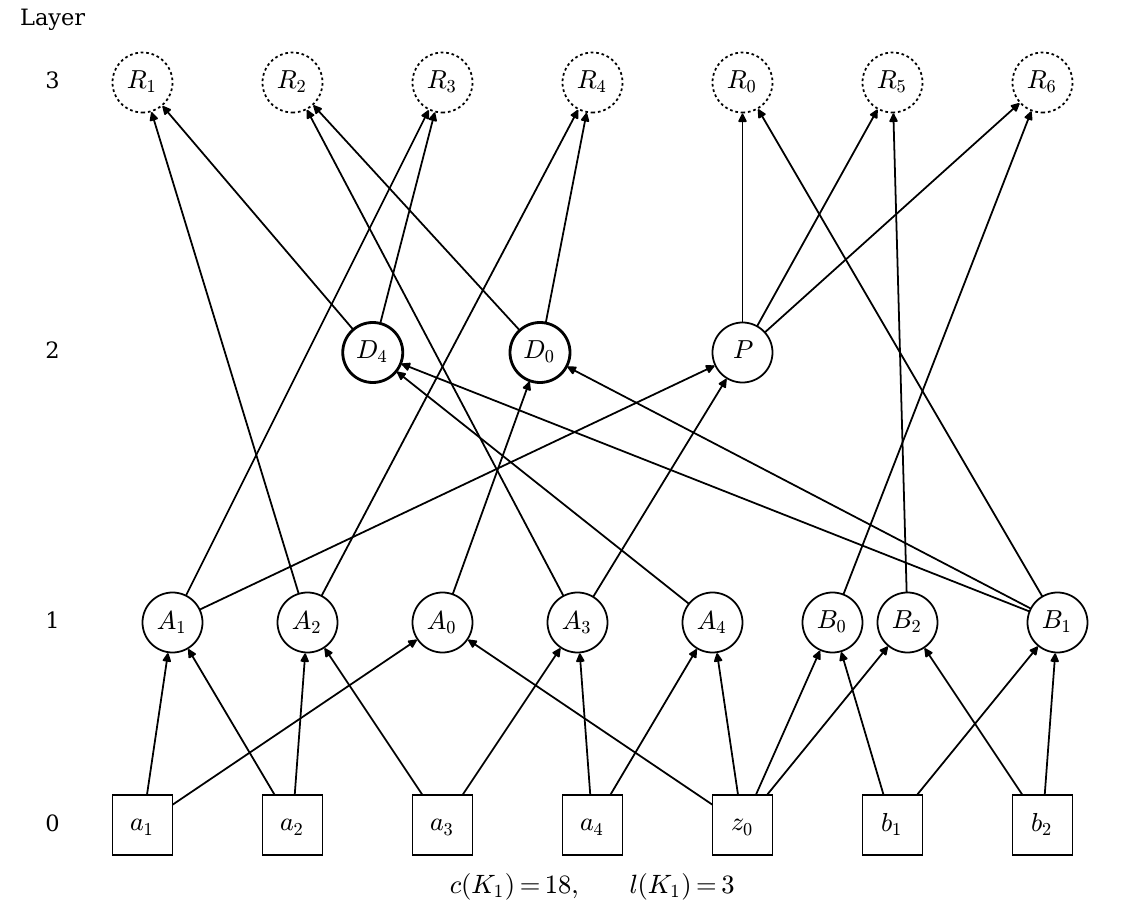}
\caption{Computation graph of $K_1$. The eight edges in Fig.~\ref{fig:input_cycles} become the eight nodes in layer one. The thick circles mark $D_4$ and $D_0$, each shared by two outputs. Each output lies directly above the input it excludes.}\label{fig:shared_core7}
\end{widefigure}

\begin{example}[Four-layer structures by output-branch fusion]\label{ex:fusion13}
Fig.~\ref{fig:fused14} shows the complete construction for $n=14$. In the order $(z_0,a_1,a_2,a_3,a_4,b_1,b_2)$, replace the seven ports of $K_1$ by the groups $G_i=\{x_{2i-1},x_{2i}\}$, $i\in[7]$. Layer one forms $T_i=(x_{2i-1},x_{2i})$ for each group. Layer two computes the eight edge aggregates of Fig.~\ref{fig:input_cycles} on these totals. Hats denote the quantities after substitution.

Consider $G_1=\{x_1,x_2\}$, with $T_1=(x_1,x_2)$ replacing $z_0$. Of the two branches of $R_0=(P,Q)$, $\widehat U_1=\widehat Q$ aggregates $x_{11},\ldots,x_{14}$ in layer two, whereas $\widehat V_1=\widehat P$ aggregates $x_3,\ldots,x_{10}$ in layer three. Forming the root in layer four and then adjoining $x_2$ or $x_1$ would require a fifth layer. We remove the root and compute
\[
W_{1,1}=(\widehat Q,x_2),\qquad W_{1,2}=(\widehat Q,x_1)
\]
in layer three, in parallel with $\widehat P$. Layer four then gives
\[
y_1=(W_{1,1},\widehat P),\qquad y_2=(W_{1,2},\widehat P).
\]
The same rule applies at every other port. For instance, $R_1=(D_4,A_2)$ excludes $a_1$, so the output excluding $x_3$ uses $W_{2,3}=(\widehat A_2,x_4)$ and $y_3=(W_{2,3},\widehat D_4)$. For every $y_j$, the partner of $x_j$ extends the shallower branch from four inputs to five. The deeper branch supplies the remaining eight, so the two branches cover exactly the $5+8=13$ inputs other than $x_j$.

\begin{widefigure}[!htb]
\centering
\includegraphics[width=\linewidth]{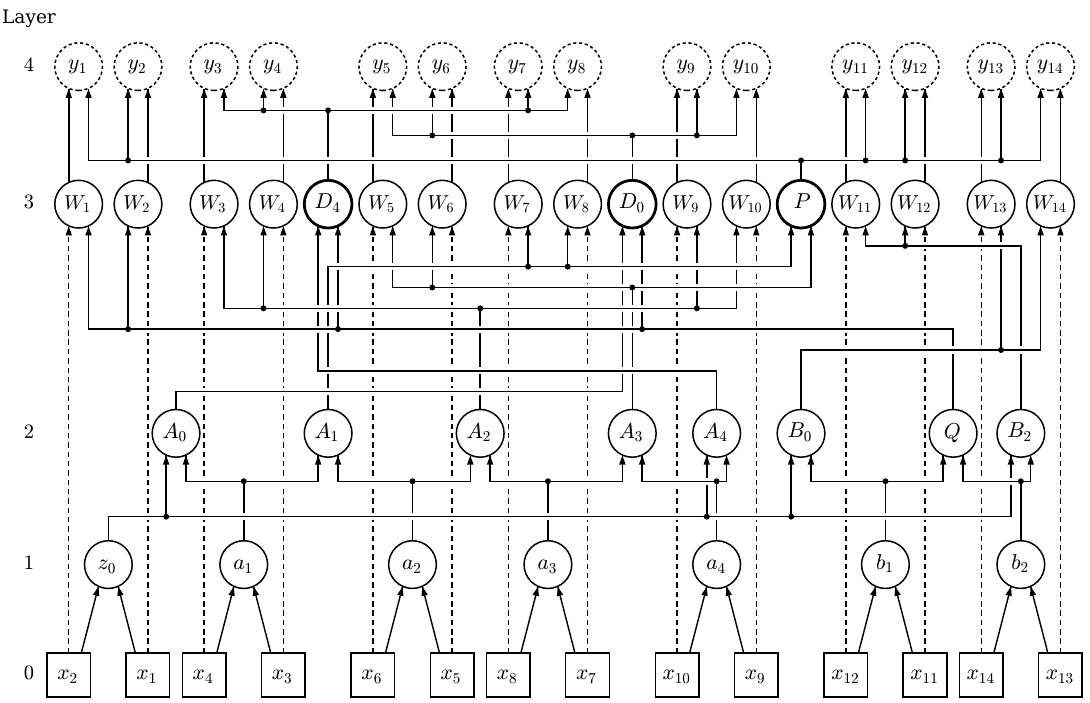}
\caption{Complete computation graph for $K^{(14)}$ with $7+8+17+14=46$ computation nodes. Each $T_i$ is labeled by its port. We omit hats and write $Q=B_1$ and $W_j=W_{i,j}$ for $x_j\in G_i$. The even-indexed input comes first in each pair so that the dashed lines run directly from each partner input to $W_j$. Thick circles mark shared eight-input results. Dots indicate fan-out. Crossings without dots are unconnected.}\label{fig:fused14}
\end{widefigure}

For $n=13$, leave $b_2$ as the singleton $G_7=\{x_{13}\}$ and retain its core output $R_6$ as $y_{13}$. The group sizes are $(2,2,2,2,2,2,1)$. Each expanded port adds one pair total, removes one core output root, and adds two intermediate nodes and two outputs, for a net increase of four nodes. Expanding six ports gives $6,8,15,13$ nodes in successive layers, so
\begin{equation}\label{eq:fusion13_exact}
c(K^{(13)})=18+6\times4=42,\qquad l(K^{(13)})=4=h(13).
\end{equation}
With all seven ports expanded, layer three computes $\widehat P$, $\widehat D_0$, $\widehat D_4$ and the fourteen $W_{i,j}$ in parallel. The four layers of Fig.~\ref{fig:fused14} thus contain $7,8,17,14$ computation nodes, giving
\begin{equation}\label{eq:fusion14_exact}
c(K^{(14)})=18+7\times4=46,\qquad l(K^{(14)})=4=h(14).
\end{equation}
\end{example}

At the same four-layer budget, Algorithm~1 of~\cite{he2022} returns $\phi_H(13,4)=45$ and $\phi_H(14,4)=50$ (the reference recurrence is specified in \hyperref[app:algorithm]{the Appendix}). The valid structures $K^{(13)}\in\cS_{13}$ and $K^{(14)}\in\cS_{14}$ save three and four computation nodes, respectively, and are explicit counterexamples to Conjecture~1 of~\cite{he2022}. For $n=13$, Hughes~\cite{hughes2026} also gave a four-layer counterexample with $43$ computation nodes.

\subsection{General Output-Branch Fusion}\label{subsec:enh_fusion}
Example~\ref{ex:fusion13} uses the time difference between two core branches to absorb a local complement before the deeper branch finishes. To apply this operation to other cores and unequal groups, we need bounds on both branch depths and on the two local tasks: forming the group total and forming its complements.

Let $K\in\cS_g$, $g\ge3$, have inputs $z_1,\ldots,z_g$ and outputs $R_1,\ldots,R_g$, where $R_i$ excludes $z_i$. Denote the two predecessors of $R_i$ by $U_i,V_i$, ordered so that $U_i$ is the shallower branch. Suppose that an integer $\tau_0$ satisfies
\begin{equation}\label{eq:enh_root_condition}
\htn(U_i)\le\tau_0-2,\qquad \htn(V_i)\le\tau_0-1,\qquad i\in[g].
\end{equation}
Partition the original inputs into nonempty groups $G_i$ of sizes $r_i=|G_i|$. Generate the total $T_i$ of each group and substitute $T_i$ for $z_i$ in the core. Write $\widehat U_i,\widehat V_i$ for the substituted predecessors. For $r_i\ge2$ and $x_j\in G_i$, let $L_{i,j}$ be the local complement of $x_j$. The ordinary connection in Fig.~\ref{fig:root_fusion}(a) waits for the completed core root before appending $L_{i,j}$. The fused connection in Fig.~\ref{fig:root_fusion}(b) removes that root and instead creates
\begin{equation}\label{eq:enh_fusion_connections}
W_{i,j}=(\widehat U_i,L_{i,j}),\qquad
y_j=(W_{i,j},\widehat V_i).
\end{equation}
For a singleton group, retain $R_i$ as its final output. The following result quantifies the exact node cost and the time saved by these connections.

\begin{widefigure}[!htb]
\centering
\includegraphics[width=0.88\linewidth]{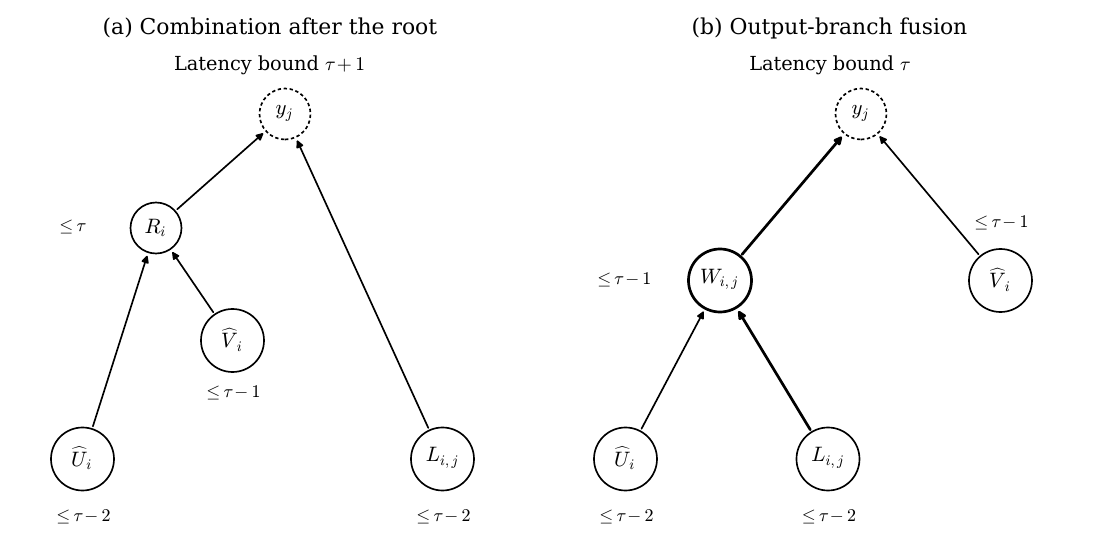}
\caption{Ordinary output connection and output-branch fusion. Circles denote existing interfaces or computation nodes, dashed circles denote outputs, and the fused branch is highlighted. Edges point upward from operands to computations. The height bounds are measured after substitution of the group totals. Fusion uses the slack in the shallower branch to meet latency budget $\tau$.}\label{fig:root_fusion}
\end{widefigure}

\begin{proposition}[Output-branch fusion]\label{prop:enh_fusion}
Suppose that $K$ satisfies \eqref{eq:enh_root_condition}. For every nonsingleton group $G_i$, suppose that a local all-but-one structure has $c_i$ computation nodes and completes all local complements within $b$ layers. Suppose further that one additional node produces its group total $T_i$ within $\ceil{\log r_i}$ layers. Set
\[
a=\max_i\ceil{\log r_i},\qquad n=\sum_{i=1}^g r_i.
\]
Then \eqref{eq:enh_fusion_connections} gives a structure $E\in\cS_n$ with
\begin{equation}\label{eq:enh_fusion_bounds}
c(E)=c(K)+\sum_{i:r_i\ge2}(c_i+2r_i),\qquad
l(E)\le\max\{a+\tau_0,b+2\}.
\end{equation}
If every group is a singleton, then $E=K$.
\end{proposition}
\begin{proof}
The two branches of a core output cover disjoint sets of groups and together exclude precisely $G_i$. Thus
\[
\supp(\widehat U_i)\mathbin{\dot\cup}\supp(\widehat V_i)
=X\setminus G_i.
\]
The local complement has support $G_i\setminus\{x_j\}$, disjoint from both branches. Each new node therefore combines disjoint supports, and the final output contains every input except $x_j$ exactly once.

A nonsingleton group contributes $c_i+1$ nodes for its local complements and total. Removing its core output root and adding two nodes for each of its $r_i$ final outputs contributes another $2r_i-1$ nodes. The net increase is $c_i+2r_i$. To see that these counts are exact after merging identical subtrees, separate the computation nodes into three support classes. Local nodes, including $T_i$, lie within one group; retained core computation nodes combine at least two complete groups; and each fusion node contains a nonempty proper subset of $G_i$ together with at least one complete other group. These classes cannot coincide. Substitution of disjoint nonempty groups preserves the original core's distinct input-labeled subtrees. Within the fusion class, different groups are distinguished by their partial group and different outputs of one group by their excluded input. A node $W_{i,j}$ also omits the nonempty branch $\widehat V_i$, so it differs from the corresponding final output. All retained and added nodes feed designated outputs, establishing the exact complexity formula.

All group totals are ready by layer $a$. Hence
\[
\htn(\widehat U_i)\le a+\tau_0-2,\qquad
\htn(\widehat V_i)\le a+\tau_0-1.
\]
For a nonsingleton group, the output height is at most
\[
\max\{\htn(\widehat U_i)+2,\htn(\widehat V_i)+1,
\htn(L_{i,j})+2\}\le\max\{a+\tau_0,b+2\}.
\]
A singleton group uses its core output directly, with height at most $a+\tau_0$. In particular, with the total budget $\tau=\max\{a+\tau_0,b+2\}$, the post-substitution interfaces satisfy
\[
\htn(\widehat U_i)\le\tau-2,\qquad
\htn(\widehat V_i)\le\tau-1,\qquad
\htn(L_{i,j})\le\tau-2,
\]
which are precisely the height bounds in Fig.~\ref{fig:root_fusion}(b).
\end{proof}

The local modules need two timing guarantees: a fast group total $T_i$ within $\ceil{\log r_i}$ layers to feed the core, and local complements $L_{i,j}$ within the potentially larger budget $b$. In Fig.~\ref{fig:root_fusion}(a), the single core root $R_i$ and the $r_i$ post-root gates use $r_i+1$ connection gates; Fig.~\ref{fig:root_fusion}(b) replaces them with $2r_i$ fusion gates. This net increase of $r_i-1$ gates saves one layer on the core path, reducing its budget from $a+\tau_0+1$ to $a+\tau_0$. Relative to $c(K)$, adding the $c_i+1$ local complement and fast-total nodes, removing one core root, and inserting the $2r_i$ fusion nodes gives the net increment $c_i+2r_i$ in \eqref{eq:enh_fusion_bounds}. For $K=K_1$, $\tau_0=3$, and the groups $r_i\in\{1,2\}$ in Example~\ref{ex:fusion13}, the parameters $a=1$, $b=0$, and $c_i=0$ recover a net contribution $2r_i=4$ per expanded pair relative to the original core.

\subsection{Two-Cycle Shared Cores}\label{subsec:enh_core}
The core $K_1$ obtains its asymmetric outputs from cyclic fragments and two shared pre-merges. To extend this mechanism, set $m=2^s$ and use $s$ doubling rounds to build height-$s$ fragments on cycles of lengths $2m+1$ and $m+1$. The remaining choice is which left fragments to pre-merge with the right private-input aggregate: as the pair $D_0,D_4$ did for $K_1$, a carefully selected set of $m$ pre-merges will serve all $2m$ left-private outputs.

Formally, fix $s\ge1$ and let $m=2^s$. The core has common input $z_0$, left private inputs $a_1,\ldots,a_{2m}$, and right private inputs $b_1,\ldots,b_m$, giving input size
\begin{equation}\label{eq:enh_core_size}
g_s=3m+1.
\end{equation}
Form a left cycle $(u_0,\ldots,u_{2m})=(z_0,a_1,\ldots,a_{2m})$ and a right cycle $(v_0,\ldots,v_m)=(z_0,b_1,\ldots,b_m)$. Apply $s$ rounds of cyclic doubling on each cycle:
\begin{equation}\label{eq:enh_cycle_fragments}
\begin{aligned}
A_j^{(0)}&=u_j,&
A_j^{(t+1)}&=(A_j^{(t)},A_{j+2^t}^{(t)}),\\
B_j^{(0)}&=v_j,&
B_j^{(t+1)}&=(B_j^{(t)},B_{j+2^t}^{(t)}),
\end{aligned}
\qquad 0\le t<s.
\end{equation}
Left and right indices are reduced modulo $2m+1$ and $m+1$, respectively. In round $t$, two adjacent fragments of length $2^t$ are joined, so their supports remain disjoint. Write $A_j=A_j^{(s)}$ and $B_j=B_j^{(s)}$. Each resulting fragment covers $m$ consecutive inputs and has height $s$; all fragments together require $(3m+2)s$ nodes. For $s=1$, the fragments correspond exactly to the eight edges in Fig.~\ref{fig:input_cycles}.

On the left cycle, the complement of $u_i$ is the disjoint union of fragments $A_{i+1}$ and $A_{i+m+1}$. Represent each required pair by an edge on vertices $0,\ldots,2m$:
\begin{equation}\label{eq:enh_root_graph}
e_i=\{i+1,i+m+1\},\qquad 0\le i\le2m.
\end{equation}
The step between endpoints is $m$, and $\gcd(m,2m+1)=\gcd(2^s,2^{s+1}+1)=1$, so these edges form one odd cycle. The edge $e_0=\{1,m+1\}$ supplies the all-left private aggregate $P$ and does not need a pre-merge with the right aggregate. Removing it leaves a path of $2m$ edges. Order its vertices deterministically by
\[
p_t\equiv1-tm\pmod{2m+1},\qquad t=0,\ldots,2m.
\]
Because $\gcd(m,2m+1)=1$, this visits all $2m+1$ vertices, with $p_0=1$ and $p_{2m}=m+1$. The consecutive pairs $\{p_t,p_{t+1}\}$ traverse precisely the $2m$ edges remaining from \eqref{eq:enh_root_graph}. Select
\begin{equation}\label{eq:enh_alternating_set}
J=\{p_1,p_3,\ldots,p_{2m-1}\}.
\end{equation}
Every remaining edge has exactly one endpoint in this size-$m$ alternating cover. For $s=1$, the path is $1,4,2,0,3$ and $J=\{4,0\}$, which recovers the two selected fragments of $K_1$.

Let $Q=B_1$ be the aggregate of all right private inputs, and create
\begin{equation}\label{eq:enh_shared_branches}
P=(A_1,A_{m+1}),\qquad
D_j=(A_j,Q)\quad(j\in J).
\end{equation}
Thus $P$ covers all left private inputs, and each $D_j$ adjoins all right private inputs to a selected left fragment. Their heights are $s+1$. Complete the core by
\begin{equation}\label{eq:enh_core_outputs}
\begin{aligned}
R_0&=(P,Q),\\
R_{a_i}&=(D_j,A_k),&&\{j,k\}=e_i,\ j\in J,\quad i\in[2m],\\
R_{b_i}&=(P,B_{i+1}),&&i\in[m].
\end{aligned}
\end{equation}
The resulting structure is denoted by $K_s$. We next verify that this shared construction supplies every complement and retains the branch-depth asymmetry needed by Proposition~\ref{prop:enh_fusion}.

\begin{proposition}[Core complexity and branch depths]\label{prop:enh_core}
The core $K_s$ belongs to $\cS_{g_s}$ and satisfies
\begin{equation}\label{eq:enh_core_metrics}
\begin{aligned}
g_s&=3\cdot2^s+1,\\
C_s:=c(K_s)&=(3\cdot2^s+2)s+4\cdot2^s+2,\\
l(K_s)&=s+2=h(g_s).
\end{aligned}
\end{equation}
The two predecessors of every output have heights $s$ and $s+1$.
\end{proposition}
\begin{proof}
The cycles intersect only at $z_0$, which is absent from $Q=B_1$. The predecessors combined in \eqref{eq:enh_shared_branches} therefore have disjoint supports. For an output excluding $a_i$, the two left fragments cover exactly the left cycle except $a_i$, and $D_j$ adds all right private inputs. For an output excluding $b_i$, $B_{i+1}$ covers the right cycle except $b_i$, while $P$ adds all left private inputs. The output $(P,Q)$ excludes $z_0$. This proves the complement condition.

The cyclic fragments contribute $(3m+2)s$ nodes, $P$ contributes one, the $D_j$ contribute $m$, and the outputs contribute $3m+1$. Hence
\[
c(K_s)=(3m+2)s+1+m+(3m+1)=(3m+2)s+4m+2.
\]
The supports distinguish nodes by cycle, fragment length, or private-input content. Every top-level fragment is used in an output or a shared branch, so every lower fragment is also used. These distinct support classes account for every computation node, and each output combines a height-$s$ fragment with a height-$(s+1)$ branch. Consequently $l(K_s)=s+2$, which equals $h(g_s)$ because $g_s-1=3\cdot2^s$.
\end{proof}

Thus $K_s$ simultaneously attains the strict minimum latency and provides branch heights $s$ and $s+1$ at every output, satisfying Proposition~\ref{prop:enh_fusion} with $\tau_0=s+2$. The case $s=1$ gives the seven-input, eighteen-node, three-layer $K_1$ in Fig.~\ref{fig:shared_core7}. The case $s=2$ gives the thirteen-input $K_2$ with $46$ nodes and four layers, retaining asymmetric root branches for further fusion, whereas the $42$-node $K^{(13)}$ is the terminal fused structure of Example~\ref{ex:fusion13}.

\subsection{Linear Complexity at Strict Minimum Latency}\label{subsec:enh_linear}
Propositions~\ref{prop:enh_fusion} and~\ref{prop:enh_core} put the strict minimum latency within reach once the local modules have fast totals and linear complexity. Set $\tau=h(n)$ and $a=\tau-s-2$. The input range in Theorem~\ref{thm:strict_min_latency} is exactly $g_s\le n\le g_s2^a$, so it permits $g_s$ groups with sizes $1\le r_i\le2^a$. Fusion requires group totals within $a$ layers and local complements within $b=\tau-2=a+s$ layers. For each nonsingleton group, $h(r_i)\le a$, so its complements can use $s$ additional layers of local allowance: $h(r_i)+s\le a+s=b$. The paired structure $S_{r_i,s}$ of Section~\ref{sec:slack} supplies this complement bound; the following lemma supplies its early group total.

\begin{lemma}[Fast totals for the grouped and paired constructions]\label{lem:enh_fast_total}
For any structure $S_{r,k}$ of Sections~\ref{sec:grouped} and~\ref{sec:slack} with $r\ge2$, one additional computation node generates the total of all $r$ inputs at height at most $\ceil{\log r}$.
\end{lemma}
\begin{proof}
First consider $B_{r,1}$ with group capacity $2^b$ and $q=\ceil{r/2^b}$ groups. Restore the one auxiliary root omitted from the outermost fast core in Section~\ref{sec:core}. Its two complementary predecessors already occur in the complement structure. Group totals have height at most $b$, and Lemma~\ref{lem:core} bounds the relative height of the auxiliary total by $\ceil{\log q}$. Thus the restored total has height at most
\[
b+\ceil{\log\ceil{r/2^b}}=\ceil{\log r}.
\]
The base cases satisfy the claim directly. If $S_{r,k}$ uses $\ell$ pairing rounds, the terminal size is $q=\ceil{r/2^\ell}$ and its interfaces are ready by layer $\ell$. Adding the auxiliary root to the terminal base structure gives a total of height at most
\[
\ell+\ceil{\log\ceil{r/2^\ell}}=\ceil{\log r}.
\]
Its two predecessors are already present, so exactly one additional node suffices.
\end{proof}

Restoring this total node lets the group feed the core early while its local complement computation continues. Its cost is canceled by the core output root removed during fusion, leaving the local complement cost plus two fusion nodes per original input. We now combine this interface property with the fixed-$s$ bound of Section~\ref{sec:slack} to prove the global linear estimate.

\begin{proof}[Proof of Theorem~\ref{thm:strict_min_latency}]
Set $\tau=h(n)$ and $a=\tau-s-2$. The assumed region is equivalent to $g_s\le n\le g_s2^a$, so the inputs can be split into $g_s$ groups with $1\le r_i\le2^a$. In each nonsingleton group use $S_{r_i,s}$; a singleton is connected directly. The local complement latency satisfies
\[
h(r_i)+s\le a+s=\tau-2,
\]
and Lemma~\ref{lem:enh_fast_total} supplies the fast total interface. The finite-size bound and its proof in Section~\ref{sec:slack} give, for fixed $s$,
\[
c(S_{r,s})\le(3+2^{1-s})r+O_s(\sqrt r\log r).
\]
Apply Proposition~\ref{prop:enh_fusion}. The two fusion nodes per input change the leading coefficient to $5+2^{1-s}$. Since $g_s$ is fixed, $C_s=O_s(1)$, and
\[
\sum_{i=1}^{g_s}\sqrt{r_i}\log r_i\le\sqrt{g_sn}\log n,
\]
the total remainder is $O_s(\sqrt n\log n)$, giving the claimed complexity bound. The construction meets budget $h(n)$; the universal latency lower bound makes this latency exact.
\end{proof}

For $s=1,2,3$, the upper input caps within a minimum-latency shell $[2^{d-1}+2,2^d+1]$, where $d=h(n)$, are $(7/8)2^d$, $(13/16)2^d$, and $(25/32)2^d$, with leading complexity terms $6n$, $(11/2)n$, and $(21/4)n$, respectively. Together with $3n-6$, these bounds establish $C^*(n,h(n))=\Theta(n)$ throughout the regions specified by Theorem~\ref{thm:strict_min_latency}. The coefficient $5+2^{1-s}$ approaches five because the local paired modules approach three nodes per input, while fusion contributes two nodes, $W_{i,j}$ and $y_j$, per input.

\section{Conclusion}\label{sec:conclusion}
The complexity--latency tradeoff of two-input extrinsic computation changes sharply above the minimum-latency boundary. Shared local trees and a fast intergroup core attain $4n+O(\sqrt n\log n)$ nodes with one additional layer, and iterated pairing extends this guarantee to $(3+2^{1-k})n+o(n)$ for every fixed $k\ge1$. Each further layer halves the coefficient gap to the universal lower bound. Along $n=2^d+1$, one additional layer reduces the optimal complexity from $\Theta(n\log n)$ to $\Theta(n)$.

Output-branch fusion exploits asymmetric root-predecessor depths to incorporate local complements within the core's latency budget. Together with two-cycle shared cores and dual-speed local modules, it yields $\Theta(n)$ complexity throughout explicit strict minimum-latency input ranges. The four-layer constructions with $42$ and $46$ nodes at $n=13$ and $14$ disprove the optimality conjecture in~\cite{he2022}.

A central open direction is to develop latency-dependent lower bounds beyond $3n-6$. Such bounds would determine whether the achievable asymptotic coefficient $3+2^{1-k}$ is sharp for fixed latency slack $k$ and characterize finite minimum-latency optima beyond the full-capacity sequence $n=2^d+1$. In particular, they could decide whether the $42$- and $46$-node constructions at $(n,\tau)=(13,4)$ and $(14,4)$ are globally optimal.

\appendix[Reference Recurrence of \texorpdfstring{\cite{he2022}}{[4]} and Graph Certificate Verification]\label{app:algorithm}
\subsection{Reference Recurrence}
Let $\phi_H(n,t)$ be the node count returned by Algorithm~1 of \cite{he2022}. Its additive grouping recurrence can be specified by
\[
\eta(N,q,b,t)=
\min_{\substack{r_1+\cdots+r_q=N\\1\le r_i\le2^b}}
\sum_{i=1}^q\bigl(\phi_H(r_i,t)+r_i+1\bigr).
\]
The singleton convention is $\phi_H(1,t)=-2$, giving a zero contribution for a singleton group. Set $\eta(0,0,b,t)=0$ and $\eta(N,0,b,t)=+\infty$ for $N>0$; an infeasible partition also has value $+\infty$. For $q\ge1$, the equivalent recurrence is
\[
\ColumnTightSpacing
\begin{layoutgather}
\eta(N,q,b,t)=\ColumnBreak
\min_{1\le r\le\min\{2^b,N-q+1\}}
\bigl\{\eta(N-r,q-1,b,t)+\phi_H(r,t)+r+1\bigr\}.
\end{layoutgather}
\]
For a candidate with $n_0$ groups and core latency $\tau_0$, retain the original capacity restriction
\begin{equation}\label{eq:he_theta}
\theta=\min\{\ceil{\log n}-\ceil{\log n_0},\ \tau-1-\tau_0\}.
\end{equation}
Thus the recursive branch is
\[
\phi_H(n,\tau)=
\min_{\substack{2\le n_0<n\\0\le\tau_0<\tau}}
\bigl\{\phi_H(n_0,\tau_0)+\eta(n,n_0,\theta,\tau-1)\bigr\},
\]
with candidates having $\theta<0$ treated as infeasible. The boundary branches are $\phi_H(2,\tau)=0$ and, for $n\ge3$, $\phi_H(n,\tau)=3n-6$ for $\tau\ge l_{\mathrm{CO}}(n)$, where $l_{\mathrm{CO}}(n)$ is given by \eqref{eq:co_min_latency}.
The remaining boundary branches are $\phi_H(n,\tau)=+\infty$ for $\tau<h(n)$ and $\phi_H(n,\tau)=n\tau$ when $n=2^\tau+1$. The recursive branch applies to all other cases. These relations fix the reference construction used in every comparison with $\phi_H$.

\subsection{Graph Certificate Verification}
Represent each input support by its singleton bit set and traverse a predecessor list in topological order. For every gate $v=(u,w)$, check that both predecessor supports are nonempty and disjoint, take their union as $\supp(v)$, and compute the height by \eqref{eq:height}. Require the $j$th designated output to have support $X\setminus\{x_j\}$. Bottom-up comparison of unordered predecessor pairs identifies equal input-labeled subtrees, and reverse traversal from the outputs identifies the retained nodes. Disjoint predecessor supports~\eqref{eq:disjoint} and the prescribed output supports then guarantee a valid shared structure in $\cS_n$; its complexity is the number of retained noninput vertices and its latency is the largest output height.

\begingroup
\linespread{0.96}\selectfont
\bibliographystyle{IEEEtran}
\bibliography{references/TIT_Binary_Tradeoff_References}
\endgroup
\end{document}